\documentclass[11pt]{article}

\usepackage[margin=1in]{geometry}
\usepackage{setspace}
\usepackage[T1]{fontenc}
\usepackage{newtxtext}
\usepackage{mathtools}
\usepackage{amsthm}
\usepackage[varvw]{newtxmath}
\usepackage{bbm}

\usepackage{graphicx}
\usepackage{float}
\usepackage{xcolor}
\usepackage{comment}

\usepackage[thmtools-compat]{keytheorems}

\usepackage[
    colorlinks=true,
    linkcolor=blue!65!black,
    citecolor=teal!75!black,
    urlcolor=blue!65!black
]{hyperref}

\usepackage[nameinlink,noabbrev]{cleveref}

\theoremstyle{plain}

\newtheorem{theorem}{Theorem}[section]
\newtheorem*{theorem*}{Theorem}
\newtheorem{lemma}[theorem]{Lemma}
\newtheorem{claim}[theorem]{Claim}

\newtheorem{corollary}[theorem]{Corollary}

\theoremstyle{definition}

\newtheorem{definition}[theorem]{Definition}
\newtheorem{observation}[theorem]{Observation}

\crefname{theorem}{Theorem}{Theorems}
\Crefname{theorem}{Theorem}{Theorems}

\crefname{lemma}{Lemma}{Lemmas}
\Crefname{lemma}{Lemma}{Lemmas}

\crefname{corollary}{Corollary}{Corollaries}
\Crefname{corollary}{Corollary}{Corollaries}

\crefname{claim}{Claim}{Claims}
\Crefname{claim}{Claim}{Claims}

\crefname{prop}{Proposition}{Propositions}
\Crefname{prop}{Proposition}{Propositions}

\crefname{definition}{Definition}{Definitions}
\Crefname{definition}{Definition}{Definitions}

\crefname{observation}{Observation}{Observations}
\Crefname{observation}{Observation}{Observations}

\crefname{section}{Section}{Sections}
\Crefname{section}{Section}{Sections}

\crefname{figure}{Figure}{Figures}
\Crefname{figure}{Figure}{Figures}

\crefformat{equation}{#2(#1)#3}
\Crefformat{equation}{#2(#1)#3}
\NewEnvironmentCopy{amsproof}{proof}

\ExplSyntaxOn
\RenewDocumentEnvironment{proof}{O{\proofname}}
  {
    \amsproof[
      \itshape
      \regex_match:nnT { \A of \s } {#1} { \proofname \space }
      #1
    ]
  }
  { \endamsproof }
\ExplSyntaxOff

\newcommand{\R}{\mathbbm{R}}

\newcommand{\Bcal}{\mathcal{B}}

\newcommand{\eps}{\varepsilon}

\newcommand*{\ones}{\mathbbm{1}}

\newcommand{\Gwtunq}{G_{E}}
\newcommand{\Gnew}{G_{E}}
\newcommand{\Ground}{G_{R}}
\newcommand{\Gmult}{G_{M}}
\newcommand{\Gsubdiv}{G_{S}}

\definecolor{thiagocolor}{RGB}{128, 0, 128}

\definecolor{kyracolor}{RGB}{154, 99, 201}
\definecolor{santoshcolor}{RGB}{25, 99, 201}

\newcommand{\op}{\text{op}}
\newcommand{\diag}{\text{diag}}

\newcommand{\poly}{\text{poly}}

\newcommand{\Leta}{L_{\eta}}
\newcommand{\newL}{\tilde{L}_{E}}
\newcommand{\Lnew}{L_E}
\newcommand{\TLnew}{\tilde{L}_E}

\newcommand{\Lwtunq}{\tilde{L}_{E}}
\newcommand{\Lround}{\tilde{L}_{R}}
\newcommand{\Lmult}{\tilde{L}_{M}}
\newcommand{\Lsubdiv}{\tilde{L}_{S}}

\newcommand{\Dround}{D_{R}}
\newcommand{\Dmult}{D_{M}}
\newcommand{\Dsubdiv}{D_{S}}
\newcommand{\Dnew}{D_{E}}

\newcommand{\Around}{A_{R}}
\newcommand{\Amult}{A_{M}}
\newcommand{\Asubdiv}{A_{S}}

\newcommand{\Pmult }{P_{M}}
\newcommand{\Psubdiv }{P_{S}}

\newcommand{\dround}{d_{R}}
\newcommand{\dmult}{d_{M}}
\newcommand{\dsubdiv}{d_{S}}
\newcommand{\dnew}{d_{E}}

\newcommand{\wnew}{w^{E}}
\newcommand{\wround}{w^{R}}

\begin{document}

\title{Polynomial Lower Bounds on Eigenvector Sweeps for Sparsest Cut}

\author{
    Kyra Gunluk\thanks{
         (kgunluk3@gatech.edu)
        School of Computer Science,
        Georgia Tech. Supported in part by NSF award CCF-2504994 and a Simons Investigator award.
    } \qquad Thiago Oliveira\thanks{
         (toliveira9@gatech.edu)
         H. Milton Stewart School of Industrial and Systems Engineering,
        Georgia Tech..
    } \\[0.5em]
    \normalsize Georgia Institute of Technology
}

\date{}

\pagenumbering{roman}
\begin{titlepage}
\maketitle
\thispagestyle{empty}

\begin{abstract}
The sparsest cut problem is a central question in combinatorial optimization. It has important applications, such as circuit design, and has connections to deep developments in theory, like the unique games conjecture.
We measure the sparsity of a cut by its conductance. Cheeger's inequality gives lower and upper bounds on the minimum conductance in terms of the second-smallest eigenvalue of the normalized Laplacian. Its proof also yields an algorithm attaining the upper bound.
It has been shown that the problem admits a \(O(\log n)\) approximation via Linear Programming and a
\(O(\sqrt{\log n})\) approximation via SDP.
In this work, we study whether spectral algorithms can achieve logarithmic bounds.

Guattery and Miller established polynomial lower bounds for a class of spectral partitioning algorithms based on the combinatorial Laplacian, even when using the first \(n^\alpha\) eigenvectors for fixed \(0<\alpha<1/4\). They also raised the question of how well spectral methods can perform when all eigenvectors are available.

We address this question for the algorithm that returns the best threshold cut obtained by sweeping every nontrivial vector in an orthonormal eigenbasis of the normalized Laplacian. We construct weighted \(n\)-vertex graphs on which even the best such cut has conductance \(\Omega(n)\) times the optimum, and unweighted simple \(n\)-vertex graphs for which the corresponding factor is \(\Omega(n^{1/6})\). Both lower bounds hold for every choice of eigenbasis, ruling out a polylogarithmic approximation guarantee for this algorithm.

\par\medskip
\noindent\textbf{Keywords:}
Graph Partitioning, Spectral Partitioning,
Graph Laplacian.
\end{abstract}

\end{titlepage}

\pagenumbering{arabic}

\section{Introduction}
Finding sparse cuts in a graph is a fundamental combinatorial optimization problem with a rich and influential history in the theory of algorithms and its connections to other areas of mathematics. 
Sparse cuts and related graph partitioning techniques have applications to VLSI layout and circuit design \cite{BL84,HK92,AK95,LR99}, sparse matrix factorization via nested dissection \cite{George73,LRT79,PSL90}, clustering \cite{NJW02,KVV04,vL07}, and image segmentation \cite{SM00,GS06,PZZ13}.

In this paper, we measure the sparsity of a cut by its conductance. Given an undirected graph $G=(V,E)$ with nonnegative edge weights, let $d(i)$ denote the weighted degree of vertex $i$, i.e., the sum of the weights of its incident edges. Since every edge crossing a cut contributes its weight to the degree sum on each side, the smaller of these two sums is an upper bound on the total weight of edges crossing the cut. The conductance of a cut is the fraction of this upper bound attained by the cut. Our goal is to find a cut of minimum conductance.
We discard zero-weight edges and isolated vertices and assume that $G$ is connected, since otherwise a zero-conductance cut is immediate. Finding an optimal cut is NP-hard \cite{ShahrokhiM90a}, and the search for approximation algorithms has led to many general techniques.

The classical spectral approach, originating in the work of Fiedler \cite{Fiedler73,Fiedler75}, provides a bridge between continuous spectral methods and discrete optimization. 
In the conductance formulation, let $v_2$ be a unit eigenvector corresponding to the second-smallest eigenvalue $\lambda_2$ of the normalized Laplacian. The spectral sweep orders the vertices by nondecreasing $v_2(i)/\sqrt{d(i)}$ and considers a \emph{threshold cut} (or \emph{sweep cut}) after each distinct value except the largest.
It returns a cut of minimum conductance among these cuts.
The algorithmic form of the graph Cheeger inequality \cite{AM85,Alon86,SJ89} gives
\[
{\lambda_2}/{2}\leq \mathrm{OPT}\leq \mathrm{ALGO}\leq \sqrt{2\lambda_2},
\]
where $\mathrm{OPT}$ is the minimum conductance and $\mathrm{ALGO}$ is the conductance of the returned cut. Thus, the algorithm guarantees $\mathrm{ALGO}\leq 2\sqrt{\mathrm{OPT}}$. Spectral methods have also been extended to use several eigenvectors for multiway partitioning and clustering \cite{HL95,NJW02,LRTV12,LOGT14}.

As a multiplicative approximation guarantee, the bound $2/\sqrt{\mathrm{OPT}}$ deteriorates as the optimal conductance decreases.
Leighton and Rao \cite{LR99} used a linear programming relaxation derived from a flow-based formulation to give an $O(\log n)$ approximation for an $n$-vertex graph.
Their work introduced influential techniques for relating flows, cuts, and graph decompositions, and subsequent work connected these ideas to metric embeddings \cite{LLR95}.

Arora-Rao-Vazirani \cite{ARV09} later showed that a stronger semidefinite programming relaxation gives an $O(\sqrt{\log n})$ approximation.
Their analysis relies on a geometric separation theorem and measure concentration, and this remains the best known polynomial-time approximation ratio for minimum conductance. Subsequent work established that, for a more general version of the problem, this SDP guarantee is tight up to constant factors \cite{NY17,CNR25}. 

Sparsest cut has also played an important role in the development of hardness of approximation. Khot and Vishnoi \cite{KV15} and Chawla et al.\ \cite{CKKRS06} established that the Unique Games Conjecture implies hardness of approximation within every constant factor for the general-demand problem. More recently, an AI-generated preprint reports such hardness for uniform sparsest cut \cite{OpenAIUniformHardness26}; combined with the standard reductions between graph-partitioning formulations \cite{ARV09}, this would also rule out every constant-factor approximation for minimum conductance unless $\mathrm{P}=\mathrm{NP}$.

While the LP and SDP methods offer polynomial-time algorithms with stronger worst-case guarantees than a single spectral sweep of Fiedler's method, solving these relaxations can be considerably more expensive in theory and practice. Meanwhile, finding eigenvectors is a benchmark problem for numerical analysis leading to extremely fast implementations for very large graphs. Moreover, when the Fiedler cut produces a poor approximation, it has been observed that higher eigenvectors can be useful. 

Gary Miller proposed a simple extension of Fiedler's algorithm. 
We compute a full orthonormal eigenbasis of the normalized Laplacian. For each \emph{nontrivial} eigenvector $v$ in this basis (that is, one with nonzero eigenvalue), we perform the same sweep using the ordering induced by $v(i)/\sqrt{d(i)}$. We return a cut of minimum conductance over all these sweeps. On a connected $n$-vertex graph, each of the $n-1$ nontrivial eigenvectors yields at most $n-1$ threshold cuts, for a total of at most $(n-1)^2$ candidate cuts.

For the standard bad examples for Fiedler's algorithm, using this extension finds cuts with near-optimal sparsity. This raises the question of whether Miller's algorithm has an approximation guarantee, possibly matching the LP or even the SDP. The problem has been posed and discussed for more than a decade. Guattery and Miller \cite{GM98} established polynomial lower bounds for a class of spectral partitioning algorithms based on the combinatorial Laplacian. Specifically, for every fixed $0<\varepsilon<1/4$, their examples force an approximation ratio of at least $n^{1/4-\varepsilon}-1$ when the first $n^\varepsilon$ nontrivial eigenvectors are used and cut quality is measured by edge expansion, a very similar quantity to conductance \cite[Theorem~7.2]{GM98}.

In this paper, we resolve the question for the all-eigenvector sweep algorithm by constructing families of graphs on which the algorithm's output has conductance polynomially larger than the optimum. We first give a construction for weighted simple graphs with polynomially bounded edge weights, then extend it to unweighted multigraphs, and finally to unweighted simple graphs.
The lower bound holds for every choice of orthonormal eigenbasis, including every choice of basis within repeated eigenspaces.

\subsection{Results}
\begin{figure}[H]
    \centering
    \begin{minipage}{0.32\textwidth}
        \centering
        \includegraphics[width=\linewidth]{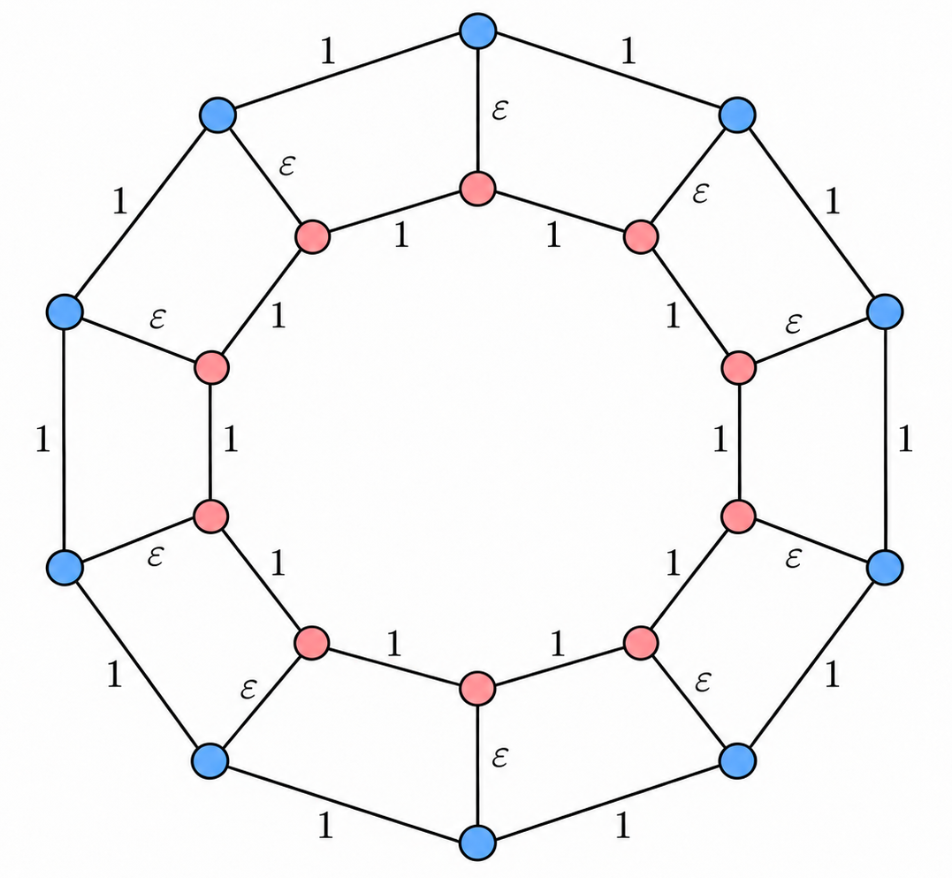}
        \caption{Weighted graph.}
        \label{fig:weighted}
    \end{minipage}\hfill
    \begin{minipage}{0.32\textwidth}
        \centering
        \includegraphics[width=\linewidth]{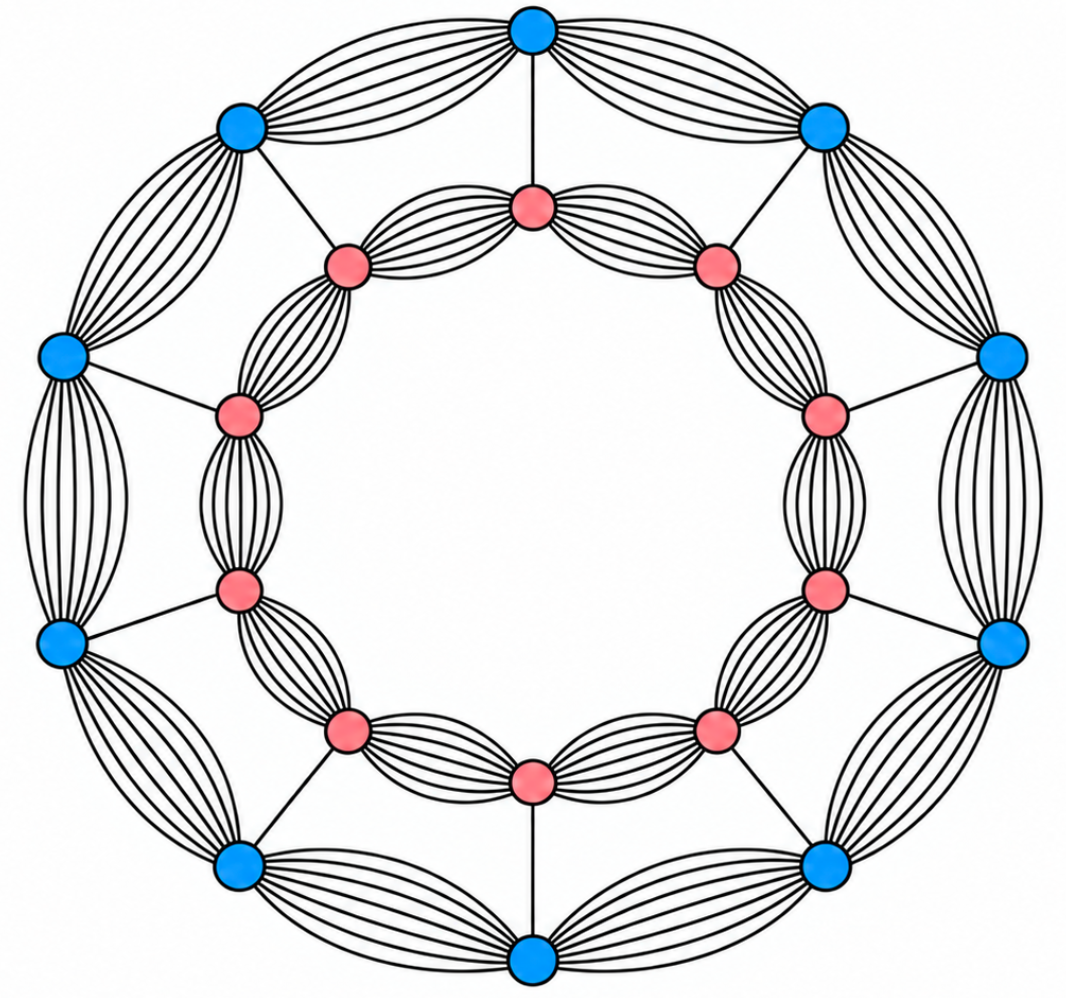}
        \caption{Multigraph.}
        \label{fig:mult}
    \end{minipage}\hfill
    \begin{minipage}{0.32\textwidth}
        \centering
        \includegraphics[width=\linewidth]{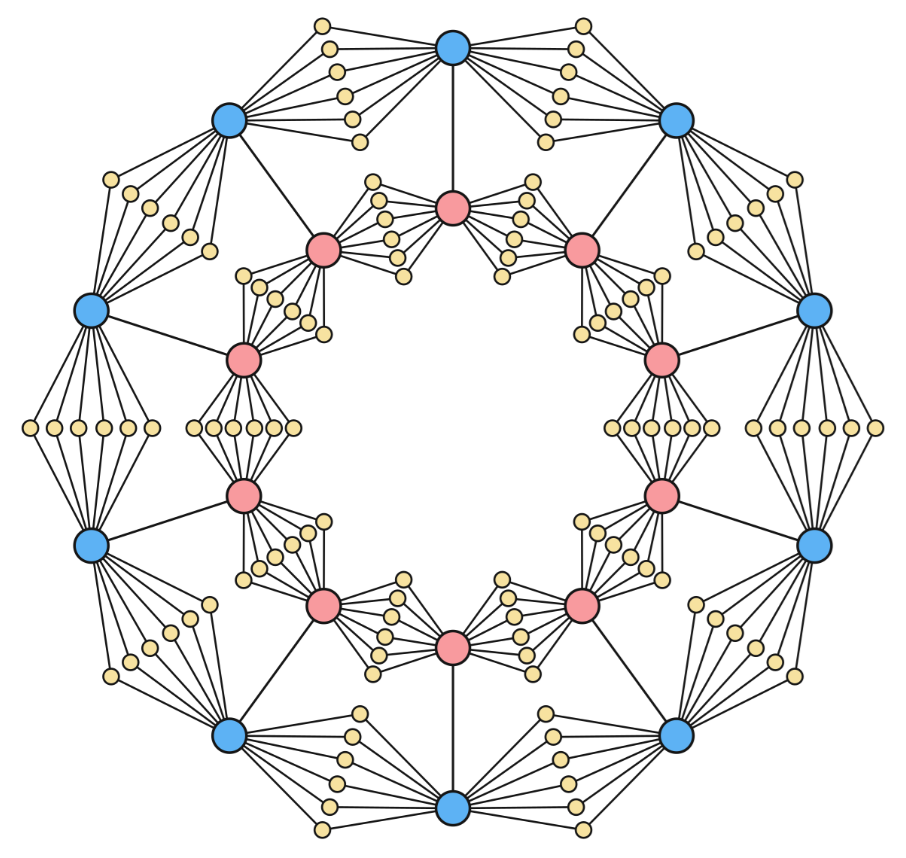}
        \caption{Subdivided graph.}
        \label{fig:subdiv}
    \end{minipage}
\end{figure}

We develop a sequence of graphs of different types for which spectral sweep cuts have conductance significantly larger than that of the optimal cut. Our first graph is a simple weighted regular graph on $2n$ vertices, where $n$ is a sufficiently large odd integer. It is the cross product of an odd cycle and an edge. As shown in \cref{fig:weighted}, a matching joins corresponding vertices of the two copies of the cycle.
We assign weight $1$ to each edge along the cycles and weight $\eps$ to each edge connecting the two cycles. We choose $\eps$ sufficiently small so that the cut separating the two cycles is the unique optimal cut, and every other cut has conductance $\Omega(n)$ times that of the optimal cut. In \cref{sec:wt}, we construct this graph and exhibit an eigenbasis of its normalized Laplacian for which no threshold cut is optimal.

We next add a small positive weight to each pair of distinct vertices, varying the weights so that the normalized Laplacian has simple spectrum. Its orthonormal eigenbasis is therefore unique up to signs and ordering. In \cref{sec:wtunq}, we prove the following theorem.
\begin{theorem}\label{thm:main-wtunq}
    For every sufficiently large odd $n$, there exists a simple weighted graph on $2n$ vertices such that, for every orthonormal eigenbasis of its normalized Laplacian, every threshold cut induced by a nontrivial eigenvector in that basis has conductance $\Omega(n)$ times the minimum conductance.
\end{theorem}

We remark that Fiedler's algorithm achieves an
$O(n)$-approximation by Theorem~2 of
\cite{KwokLLOT13a} applied with $k=n$.
Hence, our result shows that sweeping all eigenvectors
yields no asymptotic improvement in the worst-case
approximation ratio on weighted graphs and that our
$\Omega(n)$ lower bound is tight.

The next graph type we discuss is an unweighted multigraph. This graph is created by rounding weights of the previous simple weighted graph to multiples of $1/\poly(n)$, and then converting edges of weight $w$ to $w \cdot\poly(n) $ many parallel unweighted edges. \Cref{fig:mult} gives a rough sketch of the multigraph edges. For simplicity, we include only the edges of the original graph in \cref{fig:weighted} and illustrate the multiplicities using a scaling factor of approximately $1/\eps$, giving approximately $1/\eps$ parallel edges between adjacent vertices on each cycle and one edge between corresponding vertices of distinct cycles. The actual construction in \cref{sec:mult} uses a scaling factor of $O(n^5)$ and includes all perturbed edge weights. We derive a similar result to \cref{thm:main-wtunq} for these multigraphs in \cref{sec:mult}.

Our final graph is a simple unweighted graph. This graph is created from the multigraph by subdividing all edges, i.e. replacing each edge with a path of length $2$, creating many new vertices. \Cref{fig:subdiv} gives a rough sketch of the subdivided edges. Again, we only include the original edges, ignoring all the remaining edges within the graph for simplicity. Here original vertices are in red and blue, and the new vertices created during subdivision are in yellow. Our main result is for this graph, and is proved in \cref{sec:subdiv}:
\begin{theorem}\label{main}
    For infinitely many $n$, there exists a simple unweighted graph on $n$ vertices such that, for every orthonormal eigenbasis of its normalized Laplacian, every threshold cut induced by a nontrivial eigenvector in that basis has conductance $\Omega(n^{1/6})$ times the minimum conductance.
\end{theorem}

\section{Preliminaries}

We write $[n]=\{1,\dots,n\}$, denote the $i$th standard basis vector of $\R^n$ by $e_i$, and write $\ones_n$ for the $n$-dimensional all-ones vector. We omit the subscript on $\ones$ when its dimension is clear.

\subsection{Graphs and conductance}

Let $G=(V,E)$ be a connected undirected graph on at least two vertices. We write $V(G)$ and $E(G)$ when we need to specify the graph. We consider weighted and unweighted simple graphs and loopless multigraphs. We assume that all edges have positive weight. For distinct vertices $i,j\in V$, let $w_{ij}$ denote the weight of the edge $(i,j)$ in a weighted graph or its multiplicity in a multigraph. Each edge of a simple unweighted graph has weight $1$. We set $w_{ij}=0$ if $(i,j)\notin E$.

\begin{definition}[Degree]
The degree of vertex $i$ is $d(i)\coloneqq\sum_{j\in V\setminus\{i\}}w_{ij}$. Thus, in an unweighted graph, $d(i)$ counts the edges incident to $i$, including multiplicities. A graph is \emph{regular} if all vertices have the same degree.
\end{definition}

A cut of $G$ is a partition of $V$ into two nonempty sets $S$ and $T$. We write $w(S,T)\coloneqq\sum_{i\in S}\sum_{j\in T}w_{ij}$ for the total weight of the edges crossing the cut. The \emph{conductance} of the cut is
\[
    \phi(S) \coloneqq \frac{w(S,T)}{\min\{\sum_{i\in S}d(i),\sum_{i\in T}d(i)\}}.
\]
A solution to the sparsest cut problem is a cut of minimum conductance, which we call an \emph{optimal cut}.

\begin{definition}[Cross Product $G\times H$]
The cross product of two simple graphs $G$ and $H$ has vertex set $V(G)\times V(H)$. Two vertices $(u,v)$ and $(u',v')$ are adjacent if and only if either $u=u'$ and $(v,v')\in E(H)$, or $v=v'$ and $(u,u')\in E(G)$. Each edge inherits its weight from the corresponding edge of its factor.
\end{definition}

\subsection{Spectral graph theory}
The following four matrices are $|V|\times|V|$ matrices whose rows and columns are indexed by the vertices of $G$.
\begin{definition}[Degree Matrix]
The degree matrix $D_G$ is the diagonal matrix with $(D_G)_{ii}=d(i)$ for each $i\in V$.
\end{definition}
\begin{definition}[Adjacency Matrix]
The adjacency matrix $A_G$ has zero diagonal and $(A_G)_{ij}=w_{ij}$ for $i\ne j$.
\end{definition}
\begin{definition}[Laplacian]
The Laplacian of $G$ is $L_G\coloneqq D_G-A_G$.
\end{definition}
\begin{definition}[Normalized Laplacian]
Since $G$ is connected and has at least two vertices, every $d(i)$ is positive. The normalized Laplacian of $G$ is $\tilde L_G\coloneqq D_G^{-1/2}L_GD_G^{-1/2}$.
\end{definition}
When a graph is denoted by $G_X$, we abbreviate $A_{G_X}$, $D_{G_X}$, $L_{G_X}$ and $\tilde L_{G_X}$ as $A_X$, $D_X$, $L_X$ and $\tilde L_X$, respectively. Similarly, we write $w_{ij}^{X}$ for the weight of edge $(i,j)$ in $G_X$.

We call $(\lambda,v)$ an \emph{eigenpair} of a matrix $M$ if $v\ne 0$ and $Mv=\lambda v$. By the spectral theorem, every real symmetric matrix admits an orthonormal eigenbasis with real eigenvalues. Throughout, we take eigenbases to be orthonormal, so each basis vector has unit length and distinct basis vectors are orthogonal. We list eigenvalues in nondecreasing order, counted with multiplicity.

Fix an orthonormal eigenbasis $v_1,\dots,v_{|V|}$ of $\tilde L_G$ with corresponding eigenvalues $\lambda_1\leq\cdots\leq\lambda_{|V|}$. When the matrix needs to be specified, we write $v_i(\tilde L_G)$ and $\lambda_i(\tilde L_G)$. For an eigenvector $v$, we write $\lambda_v$ for its eigenvalue and $v(i)$ for its entry at vertex $i$.

The Laplacian $L_G$ is symmetric and positive semidefinite. Since $G$ is connected, the nullspace of $L_G$ is spanned by $\ones$. The normalized Laplacian $\tilde L_G$ is also symmetric and positive semidefinite, so its eigenvalues are nonnegative. Moreover, $\tilde L_G v=0$ if and only if $L_G D_G^{-1/2}v=0$, or equivalently, $D_G^{-1/2}v=c\ones$ for some $c\in\R$. Thus the smallest eigenvalue of $\tilde L_G$ is $0$. It is simple, with eigenspace spanned by $D_G^{1/2}\ones$. Furthermore, since $(x(i)-x(j))^2\leq 2(x(i)^2+x(j)^2)$, we have $x^\top L_Gx\leq 2x^\top D_Gx$ for every $x$. Substituting $x=D_G^{-1/2}y$ gives $y^\top\tilde L_Gy\leq 2y^\top y$. Hence, every eigenvalue of $\tilde L_G$ lies in $[0,2]$.

We call an eigenvector of the normalized Laplacian \emph{trivial} if its eigenvalue is zero and \emph{nontrivial} otherwise.

\begin{definition}[Threshold Cut]\label[definition]{def:threshold-cut}
Let $v$ be an eigenvector of $\tilde L_G$. For $t\in\R$, let $S_t\coloneqq\{i\in V : v(i)/\sqrt{d(i)}\leq t\}$. Whenever $\emptyset\ne S_t\subsetneq V$, the cut $(S_t,V\setminus S_t)$ is a \emph{threshold cut} (or \emph{sweep cut}) induced by $v$. A sweep of $v$ considers all such cuts. Vertices with equal values of $v(i)/\sqrt{d(i)}$ always lie on the same side.
\end{definition}

If $v$ is the trivial eigenvector, then $v=cD_G^{1/2}\ones$ for some $c\ne 0$. Hence $v(i)/\sqrt{d(i)}=c$ for every vertex $i$, so $S_t=\emptyset$ if $t<c$ and $S_t=V$ otherwise. Thus the trivial eigenvector induces no threshold cut.

\subsection{Matrix perturbation}

For a real matrix $M\in\R^{m\times n}$, we define the operator norm by $\|M\|_{\op}\coloneqq\max_{\|x\|_2=1}\|Mx\|_2$. If $M$ is symmetric, then $\|M\|_{\op}=\max_{i\in[n]}|\lambda_i(M)|$.

\begin{theorem}[Courant--Fischer--Weyl min--max principle {\cite{HJ13}}]
\label{thm:courant-fischer-weyl}
Let \(M\) be an \(n\times n\) real symmetric matrix with eigenvalues \(\lambda_1(M)\le \cdots \le \lambda_n(M)\), counted with multiplicity. For every \(k\in[n]\),
\[
  \lambda_k(M)
  = \min_{U: \dim U=k}\ \max_{x\in U\setminus\{0\}}
    \frac{x^\transp M x}{x^\transp x}
  = \max_{U: \dim U=n-k+1}\ \min_{x\in U\setminus\{0\}}
    \frac{x^\transp M x}{x^\transp x},
\]
where \(U\) ranges over the linear subspaces of \(\R^n\) of the indicated dimension.
\end{theorem}

Since $D_G^{1/2}\ones$ spans the eigenspace of $\tilde L_G$ for eigenvalue $0$, the min--max principle gives
\[
    \lambda_2(\tilde{L}_G) = \min_{\substack{x\ne 0\\ x\perp D_G^{1/2}\ones}} \frac{x^\transp \tilde{L}_G x}{x^\transp x}.
\]

For the following two theorems, let \(M,N\) be real symmetric \(n\times n\) matrices with \(n\ge 2\), and set \(\widehat M=M+N\).
\begin{theorem}[Weyl's inequality {\cite{HJ13}}]
\label{thm:weyl}
For every \(1\le i\le n\),
\[
  \lambda_i(M)+\lambda_1(N)
  \le \lambda_i(\widehat M)
  \le \lambda_i(M)+\lambda_n(N).
\]
In particular, \(\lvert\lambda_i(\widehat M)-\lambda_i(M)\rvert \le \|N\|_{\mathrm{op}}\).
\end{theorem}

\begin{theorem}[Davis--Kahan, eigenvector form {\cite{DK70,YWS15}}]
\label{thm:davis-kahan}
Fix \(1\le i\le n\) such that \(\lambda_i(M)\) is simple, and define its spectral gap by
\[
  g_i=\min_{j\ne i}\lvert\lambda_j(M)-\lambda_i(M)\rvert.
\]
If \(\|N\|_{\mathrm{op}}<g_i/2\), then \(\lambda_i(\widehat M)\) is also simple. Let \(v_i\) and \(\widehat v_i\) be unit eigenvectors of \(M\) and \(\widehat M\) for their respective \(i\)-th eigenvalues. Choose the sign of \(\widehat v_i\) so that \(v_i^\top\widehat v_i\ge 0\). Then
\[
  \|\widehat v_i-v_i\|_\infty
  \le \|\widehat v_i-v_i\|_2
  \le \frac{\sqrt{2}\,\|N\|_{\mathrm{op}}}{g_i-\|N\|_{\mathrm{op}}}
  \le \frac{2\sqrt{2}\,\|N\|_{\mathrm{op}}}{g_i}.
\]
\end{theorem}
By Weyl's inequality, the gap between \(\lambda_i(\widehat M)\) and each neighboring eigenvalue of \(\widehat M\) is at least \(g_i-2\|N\|_{\mathrm{op}}>0\). Hence \(\lambda_i(\widehat M)\) is simple. For every \(j\ne i\), Weyl's inequality gives
\[
  \lvert\lambda_i(M)-\lambda_j(\widehat M)\rvert
  \ge \lvert\lambda_i(M)-\lambda_j(M)\rvert-\|N\|_{\mathrm{op}}
  \ge g_i-\|N\|_{\mathrm{op}}.
\]
Thus, the denominator \(g_i-\|N\|_{\mathrm{op}}\) in the above theorem follows from the one-dimensional Davis--Kahan bound in \cite{YWS15}.

\section{Regular Weighted Simple Graph}\label{sec:wt}
In this section, we prove a weaker version of \cref{thm:main-wtunq}.

\begin{theorem}\label{teo:wnunq}
For every odd $n\geq3600$, there exists a simple weighted regular graph on $2n$ vertices and an orthonormal eigenbasis of its normalized Laplacian such that every threshold cut induced by a nontrivial eigenvector in that basis has conductance $\Omega(n)$ times the minimum conductance.
\end{theorem}

The distinction between this result and \cref{thm:main-wtunq} lies in the choice of eigenbasis. In fact, the graph constructed below admits an eigenbasis containing an eigenvector whose sweep recovers the optimal cut. However, since the corresponding eigenvalue has multiplicity three, we can rotate the basis within this eigenspace so that no eigenvector in the resulting basis induces the optimal cut. In \cref{sec:wtunq}, we perturb the graph to obtain the same lower bound for every orthonormal eigenbasis.

Let \(n \geq 3600\) be odd.
Let \(C_n\) denote the cycle on \(n\) vertices.
Taking vertex indices modulo $n$, the entries of $L_{C_n}$ are
\[
(L_{C_n})_{ij} = \begin{cases}
    2 &\text{ if }j = i \\
    -1 &\text{ if } j = i-1 \text{ or } j = i+1 \text{, i.e. } (i,j) \in E(C_n)\\
    0 &\text{ otherwise}
\end{cases}
\]
The spectrum of $L_{C_n}$ is well characterized. Its eigenvalues, counted with multiplicity, are given by
\[
    \alpha_k \coloneqq 2-2\cos\left(\frac{2\pi k}{n}\right), \qquad k=0,\dots,n-1.
\]
Now consider the graph $K^\eps_2$ which consists of two vertices connected by an edge of weight \(\varepsilon\).
The Laplacian of this graph is 
\[
\begin{bmatrix}
    \eps & -\eps \\ -\eps & \eps
\end{bmatrix}
\]
The eigenvalues of this Laplacian are $\mu_1 = 0$, $\mu_2 =  2\eps$, with associated eigenvectors $v_1 = \begin{bmatrix} 1 & 1\end{bmatrix}^\top$, $v_2 = \begin{bmatrix} 1 & -1\end{bmatrix}^\top$.

Finally, consider the cross product of these two graphs: \(G \coloneqq C_n \times K^\eps_2\) with
\(2n\) vertices.
We consider the vertices from one copy of the cycle to be $1, 2, \dots, n$, and the vertices from the other copy of the cycle as $n+1, n+2, \dots, 2n$.
For distinct vertices $i,j\in[2n]$, the weight $w_{ij}$ is given by
\[
w_{ij} =
\begin{cases}
    1, &\text{if $i$ and $j$ are adjacent on the same cycle},\\
    \eps, &\text{if $|i-j|=n$},\\
    0, &\text{otherwise.}
\end{cases}
\]
Set \(\theta = \tfrac{2\pi}{n}\) and fix \(\varepsilon \coloneqq 1 - \cos \left(\theta\right)\). 

This is exactly the graph depicted in \cref{fig:weighted}.

\begin{lemma}
\label{lem:uniquegoodcut}
    The cut separating the two cycles of $G$ is the unique optimal cut, and every other cut has conductance $\Omega(n)$ times that of the optimal cut.
\end{lemma}
\begin{proof}
Consider the set $S \coloneqq [n]$. Then,
\[
    \phi(S) = \frac{n\eps}{(2+\eps)n} = \frac{\eps}{2+\eps} \leq \frac{\eps}{2} \leq \frac{\pi^2}{n^2}  = O\left(\frac1{n^2}\right)\,,
\]
where the last inequality follows from the fact that $1-\cos(x) \leq x^2/2$.

Consider any other cut, and let $T$ denote its smaller side, so that $|T|\leq n$. Such a cut must separate vertices belonging to the same cycle, and hence at least two edges of weight $1$ cross the cut. Thus,
\[
    \phi(T) \geq \frac{2}{(2+\eps)|T|} \geq \frac{2}{(2+\eps)n} \geq \frac{2}{3n}= \Omega\left(\frac1n\right)\,,
\]
where the last inequality follows from $\eps \leq 1$ for sufficiently large \(n\). 

Comparing the conductance of the two cuts, we obtain
\[
    \frac{\phi(T)}{\phi(S)} \geq \frac{2}{n\eps} \geq \frac{n}{\pi^2} > 1\, ,
\]
and hence, $S$ induces the unique optimal cut, and any other cut $T$ has conductance a factor of $\Omega(n)$ worse than the optimum.
\end{proof}
Thus, to prove that the spectral algorithm has a \(\Omega(n)\) approximation factor, it is enough to show that it does not find the unique optimal cut.

We now explore the spectral properties of this graph.
The Laplacian matrix is
\[
L_G =
\begin{bmatrix}
    L_{C_n} + \eps I & -\eps I \\ -\eps I & L_{C_n} + \eps I
\end{bmatrix}
\]
The eigenvalues of $L_G$ are precisely the $2n$ pairwise sums $\alpha_k+\mu_j$, where $k\in\{0,\dots,n-1\}$ and $j\in[2]$. Thus, the eigenvalues of ${L}_G$ are
\[
    {\alpha_k} \qquad \text{and} \qquad {\alpha_k+2\eps}, \qquad k=0,\dots,n-1.
\]
Taking tensor products of vectors from orthonormal eigenbases of $L_{K^\eps_2}$ and $L_{C_n}$ gives an orthonormal eigenbasis of $L_G$. The resulting eigenvectors are as follows
\[v_0^+ = \frac1{\sqrt{2n}}\ones_{2n}\, , \quad v_0^- = \frac1{\sqrt{2n}}(\ones_{n}, - \ones_n)^\top,\quad  v_{k,c}^+\,, v_{k,s}^+\,, v_{k,c}^-\,, v_{k,s}^-\quad \forall 1 \leq k \leq \frac{n-1}2\, . \]
where for each $1 \leq k \leq ({n-1})/2$, and $i \in [n]$ we have entries
\[v_{k,c}^+(i) = v_{k,c}^-(i) = v_{k,c}^+(n + i) =  \frac1{\sqrt{n}}\cos\left(\frac{2\pi ki}n\right) \, , \quad  v_{k,c}^-(n + i) = -\frac1{\sqrt{n}}\cos\left(\frac{2\pi ki}n\right)\, .\]
\[v_{k,s}^+(i) = v_{k,s}^-(i) = v_{k,s}^+(n + i) =  \frac1{\sqrt{n}}\sin\left(\frac{2\pi ki}n\right) \, , \quad  v_{k,s}^-(n + i) = -\frac1{\sqrt{n}}\sin\left(\frac{2\pi ki}n\right)\, .\]
Our eigenvalues are as follows:
\[\lambda_0^+ = 0\, , \quad \lambda_0^- = {2\eps}\, ,\quad  \lambda_{k,c}^+\, = \lambda_{k,s}^+ = {\alpha_k}\,, \quad \lambda_{k,c}^-= \lambda_{k,s}^- = {\alpha_k + 2\eps}\,. \]
Observe that \(v^-_0\), \(v^+_{1, c}\) and \(v^+_{1, s}\) share the same eigenvalue.
Define the vectors
\[
u_1 \coloneqq \frac{v^-_0 + v^+_{1,c}}{\sqrt{2}}
\qquad \text{ and } \qquad
u_2 \coloneqq \frac{v^-_0 - v^+_{1,c}}{\sqrt{2}}.
\]
Define a new eigenbasis \(\Bcal\) by switching \(v^-_0\) and
\(v^+_{1, c}\) by the new vectors \(u_1\) and \(u_2\).
More formally, \(\Bcal\) is defined as
\[
\Bcal \coloneqq \{v^+_0, u_1, u_2, v^+_{1,s}, v^{-}_{1,c}, v^{-}_{1,s}\} \cup \{v_{k,c}^+\,, v_{k,s}^+\,, v_{k,c}^-\,, v_{k,s}^- : 2 \leq k \leq (n - 1)/2\}.
\]

We are now ready to prove the main result in this section.

\begin{proof}[of \cref{teo:wnunq}]
Set \(\rho \coloneqq \frac{1}{10 \sqrt{n}}\).
We claim that every non-constant eigenvector in \(\Bcal\), for each of the cycles, has an entry with value greater than \(\rho\) and an entry with value less than \(- \rho\).
Since $G$ is regular, the eigenvectors of $L_G$ and $\tilde L_G$ are the same. Furthermore, dividing each entry by $\sqrt{d(i)}$ preserves its sign. Thus, if $t\geq0$, then $S_t$ contains a vertex from each cycle with a negative entry. If $t<0$, then $V(G)\setminus S_t$ contains a vertex from each cycle with a positive entry. In either case, the threshold cut cannot separate the two cycles. Hence, by \cref{lem:uniquegoodcut}, the claim implies the theorem.

We start with \(u_1\).
For \(i \in [n]\), we have \(u_1(i) = \tfrac{1 + \sqrt{2} \cos(2 \pi i/n)}{2 \sqrt{n}}\), thus
\[
u_1(n) = \frac{1 + \sqrt{2}}{2 \sqrt{n}} > \rho
\quad\text{ and }\quad
u_1((n - 1)/2) = \frac{1 - \sqrt{2} \cos(\pi/n)}{2 \sqrt{n}}
< -\rho
\]
where the second inequality follows from $\sqrt{2}\cos(\pi/n)\geq\sqrt{2}\cos(\pi/6)=\sqrt{3/2}>6/5$ for $n\geq6$.
For \(i \in \{n~+~1, \dots, 2n\}\), it holds that
\(u_1(i) = \tfrac{-1 + \sqrt{2} \cos(2 \pi i/n)}{2 \sqrt{n}}\), thus
\[
u_1(2n) = \frac{-1 + \sqrt{2}}{2 \sqrt{n}} > \rho
\quad\text{ and }\quad
u_1(n + (n - 1)/2) = -\frac{1 + \sqrt{2} \cos(\pi/n)}{2 \sqrt{n}}
< -\rho.
\]
Now consider \(u_2\).
For \(i \in [n]\), we have \(u_2(i) = \tfrac{1 - \sqrt{2} \cos(2 \pi i/n)}{2 \sqrt{n}} = - u_1(n + i)\), thus
\[
u_2((n - 1)/2) = - u_1(n + (n - 1)/2) > \rho
\quad\text{ and }\quad
u_2(n) = -u_1(2n)
< -\rho.
\]
For \(i \in \{n + 1, \dots, 2n\}\), we have
\(u_2(i) = \tfrac{- 1 - \sqrt{2} \cos(2 \pi i/n)}{2 \sqrt{n}} = -u_1(i - n)\). Thus,
\[u_2(n + (n - 1)/2) = -u_1((n - 1)/2) > \rho
\quad\text{ and }\quad
u_2(2n) = -u_1(n) < -\rho.\]
To verify the claim for the remaining sine and cosine eigenvectors, observe that the sampled angles form a set of $\ell=n/\gcd(n,k)$ equally spaced angles modulo $2\pi$, where $\ell$ is odd and at least $3$. Among these angles, cosine attains $1$ and $-\cos(\pi/\ell)\leq-1/2$, while sine attains values at least $1/2$ and at most $-1/2$. Thus, after scaling by $1/\sqrt n$, both signs occur on each cycle with magnitude at least $1/(2\sqrt n)>\rho$.
\end{proof}

\section{Weighted Graph with a Unique Eigenbasis}\label{sec:wtunq}

In the previous section, we used the fact that there was an eigenspace with dimension at least \(2\) to rotate the eigenvectors and ``hide'' the sparsest cut. In this section, we will show that after rotating the eigenvectors we can add a perturbation to split the eigenspaces into one-dimensional spaces. The idea is to add rank-one matrices corresponding to the eigenspaces we want to split.
However, normalization introduces an additional difficulty, since the perturbation changes the diagonal entries of the Laplacian and hence the vertex degrees, potentially changing all eigenvectors of the normalized Laplacian.
By using matrix perturbation tools, we will be able to show that since the perturbation has small magnitude, the eigenvalues and eigenvectors will remain close to the original ones. 
Most importantly, we show that every nontrivial eigenvector of the normalized Laplacian has both a positive and a negative entry on each cycle.
We present our construction and state the main lemmas needed for the result.
We defer the proofs to Appendix \ref{sec:wtunq_pfs}.

\paragraph{Adding the complete graph}
We will need to add a small perturbation to every entry of the Laplacian matrix.
To prevent the perturbation from introducing positive off-diagonal entries, we first increase the weight of every pair of distinct vertices by a small amount.
Now, after the perturbation, we still guarantee that the resulting matrix is the Laplacian of a graph.

Set $\eta\coloneqq n^{-3}$. For every pair of distinct vertices $i,j$, increase $w_{ij}$ by $\eta$, including when $w_{ij}=0$. Denote the resulting weighted simple graph by $G_\eta$.
Denote the Laplacian of \(G_{\eta}\) as \(L_{\eta}\) which is exactly
\( L_G - \eta(\ones\ones^{\transp} - 2nI)
\).
Recall the eigenbasis $\Bcal$ constructed in \cref{sec:wt}. This increase in edge weights preserves every eigenvector in $\Bcal$. The vector $v_0^+$ remains an eigenvector with eigenvalue $0$, while every other eigenvector $v\in\Bcal$ is orthogonal to $\ones$ and therefore satisfies
\[
    \Leta v = L_Gv + 2n\eta v.
\]
Thus, every nonzero eigenvalue is increased by $2n\eta$.
\subsection{Perturbation}
Set $\delta \coloneqq \eta/1000$. We define $E = \sum_{v\in \mathcal B} \delta_v vv^\top$ to be the error/perturbation matrix we will add to \(\Leta\), where coefficients are:

\begin{table}[H]
\setlength{\abovecaptionskip}{3pt}
\setlength{\belowcaptionskip}{0pt}
\centering
\small
{%
\begin{tabular}{c|cccccccc}
\hline
Chosen vector $v$
& \,\,$v_0^+$ \,\,\,\,
& \,$u_1$ \,\,\,\,\,\,
& \,$u_2$ \,\,\,\,\,
& \,$v_{1,s}^+$ \,\,\,\,\,
& \,$v_{1,c}^-$ \,\,\,\,\,
& \,$v_{1,s}^-$ \,\,\,\,\,
& \,$v_{k,c}^+,\,v_{k,s}^-$ \,\,\,\,\,\,\,\,
& \,$v_{k,s}^+,\,v_{k,c}^-$
\\ \hline
Coefficient $\delta_v$
& $0$
& $\delta/3$
& $2\delta/3$
& $\delta$
& $\delta/2$
& $0$
& $\delta/3$ each
& $2\delta/3$ each
\\ \hline
\end{tabular}%
}
\caption{Perturbation coefficients. In the last two columns,
$2\le k\le(n-1)/2$.}
\label{tab:perturbation-coefficients}
\end{table}
Consider the matrix \(\Lnew \coloneqq \Leta + E\).
We claim that \(\Lnew\) is the Laplacian matrix of a graph.
Since $\Bcal$ is an orthonormal basis, we have $Ev=\delta_v v$ for every $v\in\Bcal$. In particular, since $\delta_{v_0^+}=0$ and $v_0^+=\frac{1}{\sqrt{2n}}\ones_{2n}$, we have $E\ones=0$ and hence $\Lnew\ones=0$. Furthermore, by \cref{tab:perturbation-coefficients},
\(
    \|E\|_{\op} = \max_{v\in\Bcal}|\delta_v| = \delta.
\)
It follows that $|E_{ij}|\leq\delta$ for every $i,j\in[2n]$. Thus, for $i\neq j$,
\(
    (\Lnew)_{ij} \leq -\eta+\delta \leq -\eta/2 < 0.
\)
Since $\Lnew$ is symmetric, has zero row sums, and has strictly negative off-diagonal entries, it is the Laplacian of a weighted graph $\Gnew$ with strictly positive edge weights.

In fact, $\Gnew$ can be obtained from $G_{\eta}$ by subtracting $E_{ij}$ from the weight of each edge $(i,j)$. Recall $w_{ij}$ is the weight of edge $(i,j)$ in the original graph in \cref{sec:wt}. Our new weights are
\[
    \wnew_{ij} = w_{ij} + \eta - E_{ij} \qquad \forall i,j \in [2n],\, i \neq j.
\]

Let $d \coloneqq 2+\eps+(2n-1)\eta$ denote the weighted degree of each vertex in $G_{\eta}$. For every $i\in[2n]$, let $q_i\coloneqq E_{ii}$. The weighted degree of vertex $i$ in $\Gnew$ is therefore
\(
    \dnew(i) = (\Lnew)_{ii} = d+q_i.
\)
Let $Q\coloneqq\diag(q_1,\dots,q_{2n})$. By \cref{tab:perturbation-coefficients}, the average diagonal entry of $Q$ is
\[
    \bar q\coloneqq\frac{1}{2n}\operatorname{tr}(E) = \frac{1}{2n}\sum_{v\in\Bcal}\delta_v = \frac{\delta}{2}-\frac{\delta}{4n}.
\]
Since the degree matrix of $\Gnew$ is $dI+Q$, its normalized Laplacian is
\[
\newL
=(dI+Q)^{-1/2}(\Leta+E)(dI+Q)^{-1/2}.
\]

\begin{restatable}{lemma}{simplespectrum}
\label{lem:simple-spectrum}
Let $\lambda_1\leq\dots\leq\lambda_{2n}$ be the eigenvalues of $\TLnew$, counted with multiplicity. Then the minimum eigenvalue gap satisfies
\[
    g_\lambda\coloneqq\min_{1\leq k<2n}(\lambda_{k+1}-\lambda_k)\geq\frac{\delta}{100}=\frac{1}{10^5n^3}.
\]
\end{restatable}

Consequently, $\newL$ has a simple spectrum, i.e., each eigenspace has dimension $1$. Thus, its orthonormal eigenbasis is unique up to sign changes and reordering.

\begin{restatable}{lemma}{eigenvectorstability}
\label{lem:eigenvector-stability}
Set $\rho\coloneqq 1/(10\sqrt{n})$. Let $\widetilde{\Bcal}$ be any orthonormal eigenbasis of $\TLnew$, and let $\tilde v_0\in\widetilde{\Bcal}$ denote the eigenvector corresponding to eigenvalue $0$. There exists a bijection $\psi:\widetilde{\Bcal}\to\Bcal$ with $\psi(\tilde v_0)=v_0^+$ such that, for every $\tilde v\in\widetilde{\Bcal}$,
\[
    \min_{\sigma\in\{-1,1\}}\|\tilde v-\sigma\psi(\tilde v)\|_\infty\leq\frac{\rho}{2}.
\]
Consequently, for every $\tilde v\in\widetilde{\Bcal}\setminus\{\tilde v_0\}$ and each of the two cycles $C$, there exist vertices $i,j\in C$ such that $\tilde v(i)\geq\rho/2$ and $\tilde v(j)\leq-\rho/2$.
\end{restatable}

Thus, every nontrivial eigenvector of $\newL$ in an orthonormal eigenbasis has both a positive and a negative entry on each cycle, each of magnitude at least $g_\nu\coloneqq\rho/2$.

\subsection{Proof of \texorpdfstring{\Cref{thm:main-wtunq}}{Theorem \ref{thm:main-wtunq}}}
We first establish the following observation, which will also be useful in \cref{sec:mult}. Let $C_1=[n]$ and $C_2=[2n]\setminus C_1$ denote the vertex sets of the two cycles in the graph $G$ constructed in \cref{sec:wt}. Recall that $w_{ij}$ denotes the weight of edge $(i,j)$ in this graph, with $w_{ij}=0$ for nonedges.

\begin{observation}\label{obs:cycle-cuts}
Suppose we add an amount in $[0,2\eta]$ to the weight of each pair of distinct vertices in the original graph. This amount may vary from pair to pair. In the resulting graph, every cut separating vertices belonging to the same cycle has conductance at least $1/(2n)$, and the cut separating the two cycles has conductance at most $11/n^2$.
\end{observation}

\begin{proof}
Observe that every vertex has weighted degree between $2$ and $2+\eps+2(2n-1)\eta\leq 4$.

Consider any cut $(S,T)$ separating vertices belonging to the same cycle. At least two edges of weight at least $1$ cross the cut. Since the smaller side contains at most $n$ vertices, its degree sum is at most $4n$. Thus, $\phi(S)\geq 2/(4n)=1/(2n)$.

On the other hand, consider the cut separating the two cycles. There are $n$ matching edges of original weight $\eps$, and each of the $n^2$ pairs of vertices belonging to different cycles gains at most $2\eta$ in weight. Since the sum of degrees on each side is at least $2n$, we have
\[
    \phi(C_1)\leq\frac{n\eps+2n^2\eta}{2n}\leq\frac{\pi^2+1}{n^2}\leq\frac{11}{n^2},
\]
where the second inequality follows from $\eps\leq 2\pi^2/n^2$ and $\eta=n^{-3}$.
\end{proof}

\begin{proof}[of \cref{thm:main-wtunq}]
Recall that the edge weights of $\Gnew$ are given by $\wnew_{ij}=w_{ij}+\eta-E_{ij}$. Since $|E_{ij}|\leq\delta<\eta$, the increase in weight satisfies $0<\eta-E_{ij}<2\eta$ for every $i\neq j$. Thus, \cref{obs:cycle-cuts} applies to $\Gnew$.

Consider any orthonormal eigenbasis $\widetilde{\Bcal}$ of $\TLnew$. By \cref{lem:eigenvector-stability}, every nontrivial eigenvector in $\widetilde{\Bcal}$ has both a positive and a negative entry on each cycle. Furthermore, dividing the entries by \(\sqrt{\dnew(i)}\) for the threshold cut does not change the sign property on each cycle. Hence, no threshold cut can separate the two cycles, and every threshold cut must separate vertices belonging to the same cycle.

Let $\mathrm{OPT}$ denote the minimum conductance of $\Gnew$. By \cref{obs:cycle-cuts}, every threshold cut $S$ satisfies
\[
    \frac{\phi_{\Gnew}(S)}{\mathrm{OPT}} \geq \frac{\phi_{\Gnew}(S)}{\phi_{\Gnew}(C_1)} \geq \frac{1/(2n)}{11/n^2} = \frac{n}{22}.
\]
Thus, for every eigenbasis of the normalized Laplacian, every threshold cut has conductance a factor of $\Omega(n)$ worse than the optimum.
\end{proof}

\section{Unweighted Multigraph Counterexample}\label{sec:mult}
In this section, we extend \cref{thm:main-wtunq} to unweighted multigraphs. We first round the edge weights of $\Gnew$ from \cref{sec:wtunq} to obtain a weighted graph $\Ground$. We do this rounding such that each weight is a rational number with a common denominator. We then scale these weights to integers and interpret them as edge multiplicities in an unweighted multigraph $\Gmult$.

\begin{theorem}\label{thm:mult}
For every sufficiently large odd $n$, there exists an unweighted multigraph on $2n$ vertices such that, for every orthonormal eigenbasis of the normalized Laplacian, every threshold cut induced by a nontrivial eigenvector in that basis has conductance $\Omega(n)$ times the minimum conductance.
\end{theorem}

Recall from \cref{sec:wtunq} that $\Gnew$ has Laplacian $\Lnew=\Leta+E$ and degree matrix $\Dnew=dI+Q$. For distinct vertices $i,j\in[2n]$, the weight of $(i,j)$ in $\Gnew$ is $\wnew_{ij}=w_{ij}+\eta-E_{ij}$, where $w_{ij}$ is its weight in $G$.

Set $K\coloneqq 10^7n^5$. For each pair of distinct vertices $i,j\in[2n]$, let $m_{ij}\coloneqq\lfloor K\wnew_{ij}+1/2\rfloor$. We assign weight $\wround_{ij}\coloneqq m_{ij}/K$ to $(i,j)$ in $\Ground$, and replace this edge with $m_{ij}$ parallel unweighted edges in multigraph $\Gmult$.

Rounding changes each weight by at most $1/2K$. Since $|E_{ij}|\leq\delta$, we have
\[
    |\wround_{ij}-(w_{ij}+\eta)|\leq |\wround_{ij}-\wnew_{ij}|+|E_{ij}|\leq\frac{1}{2K}+\delta<\eta.
\]
Thus, $w_{ij}<\wround_{ij}<w_{ij}+2\eta$, so \cref{obs:cycle-cuts} applies to $\Ground$. As in the proof of that observation, the weighted degree of each vertex $i$ in $\Ground$ is $\dround(i)\coloneqq\sum_{j\neq i}\wround_{ij}$ and satisfies $2\leq \dround(i)\leq 4$.
Furthermore, since $w_{ij}\leq 1$, we have $\wround_{ij}<1+2\eta<2$, and hence $m_{ij}<2K$. Thus, the multiplicity of each edge in $\Gmult$ is polynomial in $n$.

We next compare the normalized Laplacian $\Lround$ of $\Ground$ with the normalized Laplacian $\newL$ of $\Gnew$. The following lemma, proved in appendix \cref{sec:multi_pfs}, shows that after rounding, the bounds from \cref{sec:wtunq} still hold with $g_\lambda$ and $g_\nu$ replaced by $g_\lambda/2$ and $g_\nu/2$, respectively.

\begin{lemma}\label{lem:op-norm}
Let $\lambda'_1\leq\dots\leq\lambda'_{2n}$ be the eigenvalues of $\Lround$, counted with multiplicity. Then $|\lambda'_i-\lambda'_j|\geq g_\lambda/2$ for all distinct $i,j\in[2n]$. Furthermore, for every nontrivial unit eigenvector $v'$ of $\Lround$ and each of the two cycles $C$, there exist vertices $i,j\in C$ such that $v'(i)\geq g_\nu/2$ and $v'(j)\leq -g_\nu/2$.
\end{lemma}

The lemma below proves that there exists an explicit multigraph $\Gmult$ with the same normalized Laplacian as $\Ground$. This brief proof is included in \cref{sec:multi_pfs}.

\begin{lemma}\label{lem:makemult}
Let $K$ be a positive integer. Consider weighted simple graph ${\Ground}$ where all edge weights are of the form $w/K$ for $w \in \{0,1,2,\dots,2K\}$. Let multigraph ${\Gmult}$ be such that its vertex set is the same as that of ${\Ground}$. For every pair of distinct vertices $i,j$, the multiplicity of $(i,j)$ in $\Gmult$ is exactly $m_{ij}\coloneqq K\wround_{ij}$. The two graphs have the same normalized Laplacian, $\Lmult=\Lround$, and $\phi_{\Gmult}(S)=\phi_{\Ground}(S)$ for every cut $S$.
\end{lemma}
We can prove \cref{thm:mult} using the results from this section. 
\begin{proof}[of \cref{thm:mult}]
Consider the weighted graph $\Ground$ constructed above, and let $\Gmult$ be the multigraph created from $\Ground$ as in \cref{lem:makemult}. Consider any orthonormal eigenbasis of $\Lmult$ and any nontrivial eigenvector $v$ in this basis. By \cref{lem:makemult}, $\Lmult=\Lround$, and hence by \cref{lem:op-norm}, $v$ has both a positive and a negative entry on each cycle. Since vertex $i$ has degree $K\dround(i)$ in $\Gmult$, dividing $v(i)$ by $\sqrt{K\dround(i)}$ preserves its sign. Thus, no threshold cut induced by $v$ can separate the two cycles, and every threshold cut must separate two adjacent vertices belonging to the same cycle.

Recall $\Gwtunq$, the weighted graph from \cref{sec:wtunq} whose edge weights are $\wnew_{ij}=-(\Lnew)_{ij}=w_{ij}+\eta-E_{ij}$ for $i\neq j$. As shown above, rounding these weights to obtain $\Ground$ yields $0<\wround_{ij}-w_{ij}<2\eta$ for every pair of distinct vertices $i,j\in[2n]$, including nonedges of $G$. Let $C_1=\{1,\ldots,n\}$ and $C_2=\{n+1,\ldots,2n\}$.

Let $S$ be any threshold cut induced by $v$. Since $S$ separates vertices belonging to the same cycle and \cref{obs:cycle-cuts} applies to $\Ground$, we have $\phi_{\Ground}(S)\geq 1/(2n)$ and $\phi_{\Ground}(C_1)\leq 11/n^2$. By \cref{lem:makemult}, both bounds hold for $\Gmult$ as well.

Let $\mathrm{OPT}$ denote the minimum conductance of $\Gmult$. Then,
\[
    \frac{\phi_{\Gmult}(S)}{\mathrm{OPT}} \geq \frac{\phi_{\Gmult}(S)}{\phi_{\Gmult}(C_1)} \geq \frac{1/(2n)}{11/n^2} = \frac{n}{22}.
\]
Thus, every threshold cut has conductance a factor of $\Omega(n)$ worse than the optimum.
\end{proof}

\section{Unweighted Simple Graph Counterexample}\label{sec:subdiv}
In this section, we prove the main theorem by constructing an unweighted simple graph from the multigraph in \cref{sec:mult}.
We do so by subdividing edges, or by replacing every edge in the multigraph with a path of length $2$. 

Formally, let $\Gmult=(V,E)$ be the multigraph constructed in \cref{sec:mult}. Recall that $\Gmult$ is connected and contains an odd cycle, since it retains all edges of the original graph $G$. The subdivided graph is $\Gsubdiv=(V',E')$, where $V'=V\cup E$ and $E'=\{(i,e):i\in V,\ e\in E,\ i\in e\}$. Each parallel edge is treated as a distinct element of $E$ and gives rise to a distinct vertex in $\Gsubdiv$.
Note that since $\Gsubdiv$ only has edges between vertices of $\Gmult$ and edges of $\Gmult$, this graph is bipartite. 
Let $V_V$ be the vertices that exist in both $\Gsubdiv$ and ${\Gmult}$, and let $V_E$ be the new vertices, which were edges in ${\Gmult}$. Thus $V' = V_V \cup V_E$ and the only edges in $\Gsubdiv$ go from a vertex in $V_V$ to a vertex in $V_E$. Let $N = |V'| = |V_V| + |V_E| = |V| + |E|$.
Furthermore, $\Gsubdiv$ is connected, since subdivision preserves connectivity.

Since ${\Gmult}$ is a multigraph, its adjacency matrix $\Amult$ has entries $({\Amult})_{ij}$ equal to the number of edges between vertices $i$ and $j$. Its degree matrix $\Dmult$ has diagonal entries $(\Dmult)_{ii}=\dmult(i)$, equal to the number of edges incident to vertex $i$, counting parallel edges separately. The Laplacian of ${\Gmult}$ is $L_{M}:= \Dmult - \Amult$, and the normalized Laplacian of ${\Gmult}$ is $\Lmult = I - {\Dmult}^{-1/2}{\Amult}{\Dmult}^{-1/2}$.

Similarly, the simple graph $\Gsubdiv$ has adjacency matrix $\Asubdiv$, where $(\Asubdiv)_{ij}=1$ if $(i,j)\in E'$ and $0$ otherwise, and degree matrix $\Dsubdiv$ with diagonal entries $(\Dsubdiv)_{ii}=\dsubdiv(i)$. Since subdivision preserves the degrees of original vertices, we have $\dsubdiv(i)=\dmult(i)=K\dround(i)$ for every $i\in V_V$, while $\dsubdiv(e)=2$ for every $e\in V_E$. The normalized Laplacian of $\Gsubdiv$ is $\Lsubdiv = I - {\Dsubdiv}^{-1/2}{\Asubdiv}{\Dsubdiv}^{-1/2}$.

We prove a relation between the eigenvalues and eigenvectors of ${\Lmult}$ and ${\Lsubdiv}$. This relation appears exactly in \cite{SubdivLaplacian} for simple graphs, and we reprove it for multigraphs.

Let $\Pmult\coloneqq\Dmult^{-1/2}\Amult\Dmult^{-1/2}$ and $\Psubdiv\coloneqq\Dsubdiv^{-1/2}\Asubdiv\Dsubdiv^{-1/2}$ denote the normalized adjacency matrices of $\Gmult$ and $\Gsubdiv$, respectively.
Recall that $2n=|V|$ and let $m=|E|$, counting
parallel edges separately.

\begin{lemma}\label{lem:subdiv-eigenval}
    Let $\lambda_1,\ldots,\lambda_{2n}$ be the eigenvalues of ${\Pmult }$,
    counted with multiplicity. Then the eigenvalues of ${\Psubdiv }$
    are
    \(
        \sqrt{({1+\lambda_i})/{2}},
        \,\text{ and }\,
        -\sqrt{({1+\lambda_i})/{2}}
    \) for all $i=1,\ldots,2n,$
    together with $m-2n$ copies of $0$.
    Each of the two eigenvalues arising from $\lambda_i$
    has the same multiplicity as $\lambda_i$.
\end{lemma}
The proof of this lemma is in Appendix \cref{sec:subdiv_pfs}. The following lemma is a straightforward consequence of the previous lemma, and its brief proof also appears in Appendix \cref{sec:subdiv_pfs}.
\begin{lemma}\label{lem:subdiv-eigenvec}
    Let $u$ be an eigenvector of ${\Pmult }$ with eigenvalue
    $\lambda$, and let
    \(
        \mu=\pm\sqrt{({1+\lambda})/{2}}.
    \)
    Then ${\Psubdiv }$ has an eigenvector $v$ with eigenvalue
    $\mu$ given by
    \(
        v(i)=u(i)
    \) for all $i \in V_V$
    and
    \[
        v(e)=\frac{1}{\mu}
        \left(
            \frac{u(i)}{\sqrt{2\dsubdiv(i)}}
            +\frac{u(j)}{\sqrt{2\dsubdiv(j)}}
        \right)
        \qquad (e\in V_E\text{ with endpoints }i,j).
    \]
    Every eigenvector of ${\Psubdiv }$ with nonzero eigenvalue
    arises in this way.
    Every eigenvector of ${\Psubdiv }$ with eigenvalue $0$
    has zero entries at all vertices in $V_V$.
\end{lemma}

These lemmas show that every simple eigenvalue of $\Pmult $
produces two simple nonzero eigenvalues of $\Psubdiv $.
Consequently, if $\Pmult $ has simple spectrum, the only
possible repeated eigenvalue of $\Psubdiv $ is $0$.

Finally, since ${\Lmult}=I-\Pmult $ and
${\Lsubdiv}=I-\Psubdiv $, passing to the normalized
Laplacians replaces each eigenvalue $\mu$ by $1-\mu$
and leaves its eigenvectors unchanged. Thus every
eigenvector of ${\Lsubdiv}$ with eigenvalue
different from $1$ restricts to an eigenvector of
${\Lmult}$, while every eigenvector with
eigenvalue $1$ vanishes on $V_V$. If $\Pmult $ has simple
spectrum, all eigenvalues of ${\Lsubdiv}$
other than $1$ are simple.

We use this to prove the main theorem:
\begin{proof}[of \cref{main}]
    Consider any orthonormal eigenbasis of the normalized Laplacian $\Lsubdiv$ of $\Gsubdiv$, and let $v$ be any nontrivial eigenvector in this basis. Recall from \cref{lem:subdiv-eigenvec} and the relation $\Lsubdiv=I-\Psubdiv$ that if $v$ has eigenvalue $1$, then all its entries on $V_V$ are zero. Otherwise, its restriction to $V_V$ is an eigenvector of $\Lmult$. These properties hold for every choice of orthonormal eigenbasis, including any choice of basis for the eigenspace corresponding to eigenvalue $1$.

Let $(S,T)$ be any threshold cut induced by $v$. We consider two cases, depending on whether the cut separates any original vertices. 

First, suppose that all original vertices lie on the same side of the cut, say $S$. Recall that $\Gsubdiv$ is bipartite with bipartition $V_V,V_E$. Since $T\subseteq V_E$, every edge incident to a vertex in $T$ crosses the cut. Thus,
\[
    w(S,T)=\sum_{i\in T}\dsubdiv(i)\leq\sum_{i\in S}\dsubdiv(i).
\]
It follows that $\phi_{\Gsubdiv}(S)=1$. In particular, this case includes every threshold cut induced by an eigenvector with eigenvalue $1$, since all original vertices have identical degree-normalized entries.

Now suppose that the cut separates two original vertices. Then $v$ cannot have eigenvalue $1$, and hence its restriction $u=v|_{V_V}$ is an eigenvector of $\Lmult$. Since subdivision preserves the degrees of original vertices, we have $v(i)/\sqrt{\dsubdiv(i)}=u(i)/\sqrt{\dmult(i)}$ for every $i\in V_V$. Thus, the restriction of the cut to the original vertices is a threshold cut of $\Gmult$ induced by $u$. In particular, $u$ must be nontrivial, since a trivial eigenvector induces no threshold cuts. As in the proof of \cref{thm:mult}, this cut therefore separates two adjacent original vertices $i,j$ on the same cycle.
The $m_{ij}$ parallel edges between $i$ and $j$ become
$m_{ij}$ paths of length $2$, each contributing exactly
one crossing edge. Recall from \cref{sec:mult} that $w_{ij}<\wround_{ij}\,$. Since $(i,j)$ is an original cycle edge, we have $w_{ij}=1$, and hence $m_{ij}=K\wround_{ij}>K$.
To bound the total number of edges, recall from \cref{sec:mult} that $2\leq\dround(i)\leq4$ for every $i\in[2n]$. Thus, the number of edges in $\Gmult$ satisfies
\[
    2nK\leq m=\frac{K}{2}\sum_{i=1}^{2n}\dround(i)\leq4nK.
\]
Since $K=10^7n^5$, we have $m=\Theta(n^6)$ and hence $N=2n+m=\Theta(n^6)$.
The original vertices contribute total degree $2m$,
and the $m$ subdivision vertices, each of degree $2$,
contribute another $2m$. Hence the total degree is $4m$,
so the denominator of conductance is at most $2m$.
Therefore,
\[
    \phi(S)\geq\frac{m_{ij}}{2m}>\frac{K}{2m}\geq\frac{K}{8nK}=\frac{1}{8n}.
\]
Since $N=\Theta(n^6)$, it follows that $\phi(S)=\Omega(N^{-1/6})$.

On the other hand, consider the candidate cut in which
$S_0$ consists of $C_1$, the original vertices of the first
cycle, and all subdivision vertices whose two endpoints
lie in $C_1$. Every original edge between the two cycles
becomes a path with exactly one crossing edge.
For an original edge whose endpoints lie on the same
cycle, both endpoints and its subdivision vertex lie
on the same side, so neither edge of the path crosses.
Hence the number of crossing edges is the same as for
the cut separating the cycles in $\Gmult$.
Moreover, original vertex degrees are unchanged, and
each side contains all the original vertices from its
corresponding cycle. Thus the degree sum on each side,
including subdivision vertices, is at least that of
the corresponding cycle in $\Gmult$.
Using the bound established in the proof of
\cref{thm:mult}, we obtain
\[
    \phi_{\Gsubdiv}(S_0)\leq\phi_{\Gmult}(C_1)\leq\frac{11}{n^2}.
\]
Let $\mathrm{OPT}$ denote the minimum conductance of $\Gsubdiv$. In both cases, every threshold cut $S$ satisfies $\phi_{\Gsubdiv}(S)\geq 1/(8n)$. Hence,
\[
    \frac{\phi_{\Gsubdiv}(S)}{\mathrm{OPT}}\geq\frac{\phi_{\Gsubdiv}(S)}{\phi_{\Gsubdiv}(S_0)}\geq\frac{1/(8n)}{11/n^2}=\frac{n}{88}.
\]
Since $N=\Theta(n^6)$, every threshold cut has conductance $\Omega(N^{1/6})$ times the minimum conductance. As $n$ ranges over sufficiently large odd integers, this construction yields infinitely many graph sizes $N$, proving \cref{main}.
\end{proof}

\section{Future Directions}

The $\Omega(n)$ lower bound in \cref{thm:main-wtunq}
is tight up to constant factors. Taking $k=n$ in the
bound of Kwok et al.~\cite{KwokLLOT13a} gives an
$O(n)$-approximation for the Fiedler sweep, since
$\lambda_n\geq 1$ and $\lambda_2\leq 2\,\mathrm{OPT}$.
The all-eigenvector sweep algorithm inherits this
guarantee because it sweeps the second eigenvector
of the chosen basis. What is the tight worst-case
approximation ratio of this algorithm on simple
unweighted graphs? Either constructing an example with an  \(\Omega(n)\) gap or proving a sublinear approximation for the all-eigenvectors algorithm would be an exciting result.

Algorithms for multiway partitioning use several
eigenvectors jointly to embed the vertices of a
graph~\cite{LOGT14,LRTV12}. This motivates a related
question for minimum conductance.
Is there an algorithm considering \(k = k(n)\) eignevectors at a time that achieves a \(O(\log n)\) approximation factor? Can we find such a combination efficiently?

\section*{Acknowledgments}

We thank Santosh Vempala for bringing this problem
to our attention and for sharing Gary Miller's
conjecture with us. We are also grateful to him
for helpful discussions throughout this project
and for his comments on earlier drafts.
Thiago Oliveira thanks Mohit Singh and Sahil
Singla for related discussions.

\section*{Use of AI tools}
The weighted counterexample came from multiple interactions between the authors and ChatGPT (OpenAI, model Astra 6).
The authors worked on understanding, simplifying, and expanding the counterexample to the unweighted case.
LLMs were also used in editing and helping present some of the technical arguments.

\bibliographystyle{alpha}
\bibliography{main}
\pagebreak
\appendix

\section{Proofs from \texorpdfstring{\Cref{sec:wtunq}}{Section \ref{sec:wtunq}}}
\label{sec:wtunq_pfs}

We start with a few auxiliary lemmas that will be used to prove the results from \cref{sec:wtunq}.

\begin{lemma}
\label{lemma:LGgap}
    For every \(i, j \in [2n]\) such that \(\lambda_i(L_G) \neq \lambda_j(L_G)\),
    we have that \(|\lambda_i(L_G) - \lambda_j(L_G)| \geq \varepsilon\).
\end{lemma}
\begin{proof}
Recall that $\alpha_k=2-2\cos(2\pi k/n)$ for $k=0,\dots,n-1$. Since $\alpha_{n-k}=\alpha_k$ for $1\leq k<n$, it suffices to consider $0\leq k\leq(n-1)/2$. For each such $k$, the two eigenvalues $\alpha_k$ and $\alpha_k+2\eps$ differ by $2\eps$. Furthermore, $\alpha_0+2\eps=\alpha_1$. For $1\leq k\leq(n-3)/2$, we have $(2k+1)\pi/n\in[2\pi/n,\pi-2\pi/n]$. Thus, by standard trigonometric identities, we obtain
    \[\alpha_{k+1} - \alpha_k = 4 \sin\left(\frac{(2k+1)\pi}n\right)\sin\left(\frac\pi n\right) \geq 4\sin\left(\frac{2\pi}n\right)\sin\left(\frac\pi n\right) = 2\alpha_1\cos\left(\frac\pi n\right) \geq 3\eps.\]
    Thus, $\alpha_{k+1}-(\alpha_k+2\eps)\geq\eps$ throughout this range. Consequently, any two distinct eigenvalues of $L_G$ differ by at least $\eps$.
\end{proof}

\begin{restatable}{lemma}{qstructurelemma}
\label{lem:q-structure}
    Set \(\bar q \coloneqq \tfrac{\delta}{2} - \tfrac{\delta}{4n}\).
    Then
    \(
    Q = \bar q I + H,
    \)
    where \(H\) is a diagonal matrix with \(\|H\|_{\op} \leq \tfrac{\delta}{4n}\).
\end{restatable}

\begin{proof}
For each \(v\in\Bcal\), let \(\delta_v\) denote its perturbation
coefficient. Since \(\Bcal\) is an orthonormal basis, we have
\[
E=\frac{\delta}{2}I+
\sum_{v\in\Bcal}
\left(\delta_v-\frac{\delta}{2}\right)vv^\transp.
\]

Observe that \(v_{k,c}^+\) and \(v_{k,c}^-\) have identical
squared entries, as do \(v_{k,s}^+\) and \(v_{k,s}^-\).
Whenever both vectors belong to \(\Bcal\), their perturbation
coefficients sum to \(\delta\), so their contributions to the
diagonal of the sum cancel. Moreover, \(v_{1,c}^-\) has
coefficient \(\delta/2\). Thus, only \(v_0^+,u_1,u_2\)
contribute, giving, for every \(i\in[2n]\),
\[
\begin{aligned}
q_i
&=\frac{\delta}{2}
-\frac{\delta}{2}v_0^+(i)^2
+\frac{\delta}{6}\bigl(u_2(i)^2-u_1(i)^2\bigr)\\
&=\bar q-\frac{\delta}{3}v_0^-(i)v_{1,c}^+(i),
\end{aligned}
\]
where the second equality follows from the definitions of
\(u_1\) and \(u_2\).

Consequently, \(Q=\bar q I+H\), where \(H\) is diagonal and,
for every \(i\in[n]\),
\[
H_{ii}=-H_{n+i,n+i}
=-\frac{\delta}{3\sqrt{2}n}\cos(i\theta).
\]
In particular,
\[
\|H\|_{\op}
\leq\frac{\delta}{3\sqrt{2}n}
\leq\frac{\delta}{4n}.
\qedhere
\]
\end{proof}

\begin{corollary}
\label{cor:psdQ}
    The matrix \(Q\) satisfies
    \[
    0 \preceq \left(\frac{\delta}{2} - \frac{\delta}{2n} \right) I \preceq Q \preceq \frac{\delta}{2} I.
    \]
\end{corollary}
\begin{proof}
    Follows from the bound on the spectral norm of \(H\).
\end{proof}

\simplespectrum*

\begin{proof}
We first prove that the perturbation $E$ ensures that $\Lnew$ has a simple spectrum. We then show that normalization by $dI+Q$ preserves the separation between distinct eigenvalues up to a constant factor.
    \begin{claim}
    \label{cla:LEsimple}
        For \(i, j \in [2n]\) with \(i \neq j\), it holds that
        \[
        |\lambda_i(\Lnew) - \lambda_j(\Lnew)| \geq \frac{\delta}{3}.
        \]
    \end{claim}
    \begin{proof}
        Since \(\Lnew = L_{\eta} + E\), and \(E\) is constructed from the eigenbasis \(\Bcal\) of \(L_{\eta}\), we have that \(\Bcal\) is also an eigenbasis of \(\Lnew\).
        Furthermore, for every \(v \in \Bcal\)
        \begin{equation}
            \label{eq:decomp1}
            \lambda_v(\Lnew) = \lambda_v(L_{\eta}) + \delta_v.
        \end{equation}
        Let \(u\) and \(v\) be two distinct eigenvectors in \(\Bcal\).
        If \(\lambda_u(L_{\eta}) = \lambda_v(L_{\eta})\)
        we have \(|\delta_u - \delta_v| \geq \delta/3\) by the construction of \(E\).
        Now suppose that $\lambda_u(L_\eta)\neq\lambda_v(L_\eta)$. Recall from \cref{sec:wtunq} that every nonzero eigenvalue of $L_G$ increases by $2n\eta$, while the zero eigenvalue remains unchanged. Thus, the separation between distinct eigenvalues cannot decrease. By \cref{lemma:LGgap}, we have
        \[
            |\lambda_u(L_{\eta}) - \lambda_v(L_{\eta})|\geq \varepsilon.
        \]
        And so
        \[
        |\lambda_u(\Lnew) - \lambda_v(\Lnew)|
        =
        |\lambda_u(L_{\eta}) + \delta_u - \lambda_v(L_{\eta}) - \delta_v|
        \geq
        |\lambda_u(L_{\eta}) - \lambda_v(L_{\eta})| -
        |\delta_u - \delta_v|
        \geq
        \varepsilon - \delta
        \geq \frac{\delta}{3}.
        \]
        The chain of inequalities follows from \eqref{eq:decomp1}, the triangle inequality, and the fact that $\eps=2\sin^2(\pi/n)\geq 8/n^2$, whereas $\delta=1/(1000n^3)$. Here we use $\sin x\geq 2x/\pi$ for $x\in[0,\pi/2]$.
    \end{proof}
    
    Let \(v \in \Bcal\) and suppose that \(\lambda_v\)
    is the \(k\)-th smallest eigenvalue of \(\Lnew\).
    Since there are no ties between the eigenvalues of \(\Lnew\), the value \(k\) is uniquely defined.
    We claim
    \begin{equation}
        \label{eq:sandwicheigen}
        \frac{\lambda_v(\Lnew)}{d + \delta/2}
        \leq
        \lambda_k(\TLnew)
        \leq
        \frac{\lambda_v(\Lnew)}{d + \delta/2 - \delta/2n}.
    \end{equation}
    This will follow from the Courant-Fischer-Weyl Theorem.
    
    By the min-max Theorem, there is a subspace \(L_v\) with
    dimension \(k\) such that 
    \[
    \lambda_v(\Lnew) = \max_{x \in L_v\setminus \{0\}} \frac{x^\transp \Lnew x}{ x^\transp x}.
    \]
    Consider now the space \((dI + Q)^{1/2}L_v\) since \(dI + Q\) is positive definite, by \Cref{cor:psdQ}, this space has dimension \(k\). Thus,
    \begin{align*}
        \lambda_k(\newL)
        &\leq
        \max_{y \in (dI + Q)^{1/2}L_v \setminus \{0\}}
        \frac{y^\transp \TLnew y}{ y^\transp y}
        &&\text{by min-max Theorem}\\
        &=
        \max_{x \in L_v \setminus \{0\}}
        \frac{x^\transp \Lnew x}{ x^\transp(dI + Q)x}
        &&\text{by change of variables \(y = (dI + Q)^{1/2}x\)}\\
        &\leq
        \max_{x \in L_v \setminus \{0\}}
        \frac{x^\transp \Lnew x}{(d + \delta/2 - \delta/2n) x^\transp x}
        &&\text{by \cref{cor:psdQ}}\\
        &=
        \frac{\lambda_v(\Lnew)}{d + \delta/2 - \delta/2n}
        &&\text{by definition of \(L_v\)}.
    \end{align*}
    Similarly, by the min-max theorem, there is a subspace \(U_v\) with
    dimension \(2n - k + 1\) such that 
    \[
    \lambda_v(\Lnew) = \min_{x \in U_v\setminus \{0\}} \frac{x^\transp \Lnew x}{ x^\transp x}.
    \]
    Consider now the space \((dI + Q)^{1/2}U_v\) since \(dI + Q\) is positive definite  this space has dimension \(2n- k + 1\). Thus,
    \begin{align*}
        \lambda_k(\newL)
        &\geq
        \min_{y \in (dI + Q)^{1/2}U_v \setminus \{0\}}
        \frac{y^\transp \newL y}{ y^\transp y}
        &&\text{by min-max Theorem}\\
        &=
        \min_{x \in U_v \setminus \{0\}}
        \frac{x^\transp \Lnew x}{ x^\transp(dI + Q)x}
        &&\text{by change of variables \(y = (dI + Q)^{1/2}x\)}\\
        &\geq
        \min_{x \in U_v \setminus \{0\}}
        \frac{x^\transp \Lnew x}{(d + \delta/2) x^\transp x}
        &&\text{by \cref{cor:psdQ}}\\
        &=
        \frac{\lambda_v(\Lnew)}{d + \delta/2}
        &&\text{by definition of \(U_v\)}.
    \end{align*}
    This finishes the proof of \cref{eq:sandwicheigen}.

To finish the proof, fix $1\leq k<2n$ and let $u,v\in\Bcal$ be the eigenvectors associated with the $(k+1)$-th and $k$-th smallest eigenvalues of $\Lnew$, respectively.
    Applying the lower bound in \eqref{eq:sandwicheigen} to $\lambda_{k+1}(\newL)$ and the upper bound to $\lambda_k(\newL)$, we obtain
\begin{align*}
    (d+\delta/2)\bigl(\lambda_{k+1}(\newL)-\lambda_k(\newL)\bigr)
    \geq \lambda_u(\Lnew)-\lambda_v(\Lnew)-\frac{\delta}{2n}\lambda_k(\newL)\geq \frac{\delta}{3}-\frac{\delta}{n},
\end{align*}
where the last inequality follows from the claim and the fact that $\lambda_k(\newL)\leq 2$. Since $d+\delta/2\leq 4$ and $n$ sufficiently large, it follows that
\[
    \lambda_{k+1}(\newL)-\lambda_k(\newL)
    \geq \frac{\delta}{4}\left(\frac13-\frac1n\right)
    \geq \frac{\delta}{100} \, .\qedhere
\]
\end{proof}

\eigenvectorstability*

\begin{proof}
    Consider \(\Bcal\) ordered by the eigenvalues in \(\Lnew\),
    as we proved in \cref{cla:LEsimple} there are no ties, so the order is uniquely defined. We denote the eigenvectors by
    \(v_1, \dots, v_{2n}\) with eigenvalues \(\lambda_1, \dots, \lambda_{2n}\).
    Consider \(\Tilde{\Bcal}\) ordered by the eigenvalues in
    \(\TLnew\), as proved in \cref{lem:simple-spectrum}, there are no ties.
    We denote the eigenvectors by \(\tilde v_1, \dots, \tilde v_{2n}\) with eigenvalues \(\tilde \lambda_1, \dots, \tilde \lambda_{2n}\).
    We claim that the map taking \(\tilde v_i \to v_i\) for every \(i \in [2n]\) will satisfy the statement's requirements.

    Fix \(i \in [2n]\). Note that since
    \[
    (dI + Q)^{-1/2} \Lnew (dI + Q)^{-1/2} \tilde v_i = \tilde \lambda_i \tilde v_i,
    \]
    if we define \[x \coloneqq \frac{(dI + Q)^{-1/2} \tilde v_i}{\|(dI + Q)^{-1/2} \tilde v_i\|},\] it holds that
    \(
    \Lnew x = \tilde \lambda_i (dI + Q) x.
    \)
    We will now prove that \(x\) is close to \(v_i\) and to \(\tilde v_i\).

    We start by proving that \(\|\tilde v_i - x\| \leq \delta/n\). Note that, since \(x\) and \(\tilde v_i\) are unit vectors, we can write
    \[
    \tilde v_i = \frac{(dI + Q)^{1/2} x}{\|(dI + Q)^{1/2} x\|}
    \]
    For every $j \in [2n]$, define
\[
r_j := \frac{\sqrt{d+q_j}}{\|(dI+Q)^{1/2}x\|}.
\]
Thus, $\widetilde{v}_i(j)=r_jx(j)$. From \Cref{cor:psdQ}
and the fact that $\|x\|_2=1$, we obtain
\[
r_j \in
\left[
\frac{\sqrt{d+\delta/2-\delta/(2n)}}{\sqrt{d+\delta/2}},
\frac{\sqrt{d+\delta/2}}{\sqrt{d+\delta/2-\delta/(2n)}}
\right].
\]
Using that $\sqrt{\alpha}\geq\alpha$ for
$\alpha\in[0,1]$ and $\sqrt{\alpha}\leq\alpha$
for $\alpha\geq1$, together with the fact that $d\geq2$,
we obtain
\[
r_j \in
\left[
1-\frac{\delta}{n},
1+\frac{\delta}{2n}
\right].
\]
Consequently, $|r_j-1|\leq\delta/n$. Therefore, for every
$j\in[2n]$, we have
\[
|\widetilde{v}_i(j)-x(j)|
= |x(j)|\,|r_j-1|
\leq |x(j)|\frac{\delta}{n}.
\]
Summing over all coordinates, we obtain
\begin{equation}
\|\widetilde{v}_i-x\|_2\leq\frac{\delta}{n}.
\end{equation}

    We will now bound the norm of \(v_i - x\).
    Since \(\Bcal\) is an orthonormal basis, there are coefficients \(c\) such that
    \[
    x = \sum_{j = 1}^{2n} c_j v_j,
    \]
    moreover, the coefficients are given by \(c_j = \langle v_j, x \rangle\).
    If \(c_i < 0\), change \(v_i\) by \(-v_i\) and \(c_i\) by \(-c_i\), this is equivalent to the choice of \(\sigma\)
    from the statement. Thus, we can ensure that \(c_i \geq 0\).

    Recall that \(x\) satisfies \(\Lnew x = \tilde \lambda_i (dI + Q)x\), hence, using the decomposition from
    \cref{lem:q-structure}, we obtain \((\Lnew - \tilde \lambda_i \cdot (d + \bar q)I)x = \tilde \lambda_i H x\).
    If we take the inner product with \(v_j\), for any \(j \in [2n]\), we obtain
    \begin{equation}
        \label{eq:mainlem42}
        (\lambda_j- \tilde \lambda_i \cdot (d + \bar q))c_j
        = \tilde \lambda_i \langle v_j, H x \rangle.
    \end{equation}

    By triangle inequality, we have
    \[
    |\lambda_j- \tilde \lambda_i \cdot (d + \bar q)|
    \geq |\lambda_j - \lambda_i| - |\lambda_i - \tilde \lambda_i \cdot (d + \bar q)|.
    \]
    By \cref{cla:LEsimple}, we have \(|\lambda_j - \lambda_i| \geq \tfrac{\delta}{3}\) for every \(j \neq i\). By \cref{eq:sandwicheigen}, it holds that
    \[
    \frac{\lambda_i}{d + \bar q + \delta/4n}
    \leq \tilde \lambda_i 
    \leq \frac{\lambda_i}{d + \bar q - \delta/4n}
    \implies
    \lambda_i \left(1 - \frac{\delta}{4n}\right)
    \leq
    \tilde \lambda_i (d + \bar q)
    \leq
    \lambda_i \left(1 + \frac{\delta}{4n}\right).
    \]
    Combining the previous bounds with \(\lambda_i \leq 6\) (two times the maximum degree of the graph),
    we have
    \[
    |\lambda_j- \tilde \lambda_i \cdot (d + \bar q)|
    \geq \frac{\delta}{3}- \frac{3\delta}{2n} \geq \frac{\delta}{4}.
    \]
    Using \cref{eq:mainlem42} and summing over all \(j \neq i\), we get
    \[
    \frac{\delta^2}{16}\sum_{j \neq i} c_j^2
    \leq
    \sum_{j \neq i} (\lambda_j- \tilde \lambda_i \cdot (d + \bar q))^2 c_j^2
    =
    \tilde \lambda^2_i \sum_{j \neq i} \langle v_j, H x \rangle^2
    \leq
    \tilde \lambda^2_i \|Hx\|^2 \leq
    \tilde \lambda^2_i \frac{\delta^2}{16 n^2}.
    \]
    Consequently, using \(\tilde \lambda_i \leq 2\)
    \[
        1 - c_i^2 = \sum_{j \neq i} c_j^2 \leq \frac{4}{n^2}
    \]

    Finally,
    \[
    \|v_i - x\|^2 = 2(1 - c_i) \leq 2(1 - c_i^2) \leq \frac{8}{n^2}
    \]
    Hence,
    \[
    \|\tilde v_i - v_i\|_{\infty} \leq \|\tilde v_i - v_i\|
    \leq \| \tilde v_i - x\| + \|x - v_i\| \leq
    \frac{\delta}{n} + \frac{2\sqrt{2}}{n} \leq
    \frac{3}{n} \leq
    \frac1{20\sqrt{n}}
    = \frac{\rho}{2},
    \]
    in the last inequality we used that \(n \geq 3600\).
\end{proof}

\section{Proofs for constructing the Multigraph}\label{sec:multi_pfs}
In this section we complete the proofs of lemmas introduced in \cref{sec:mult}.
Recall the following definitions and properties from \cref{sec:wtunq} and \cref{sec:mult}:

$\Gwtunq$ has Laplacian $\Lnew=\Leta+E$ and degree matrix $\Dnew=dI+Q$, where $d=2+\eps+(2n-1)\eta$. Thus, its normalized Laplacian is $\Lwtunq=\Dnew^{-1/2}\Lnew\Dnew^{-1/2}$. Here, $Q=\diag(q_1,\dots,q_{2n})$, where $q_i=E_{ii}$ and $0\leq q_i\leq\delta/2$ for every $i\in[2n]$ by \cref{cor:psdQ}. Thus, every vertex $i$ in $\Gwtunq$ has weighted degree $\dnew(i)=(\Dnew)_{ii}=d+q_i$, and $d\leq\dnew(i)\leq d+\delta/2$.
Recall that the edge weights in this graph are $\wnew_{ij}=-(\Lnew)_{ij}=w_{ij}+\eta-E_{ij}>0$ for every pair of distinct vertices $i,j\in[2n]$.
Recall that $K=10^7n^5$ and $m_{ij}=\lfloor K\wnew_{ij}+1/2\rfloor$. The weights of our new graph $\Ground$ are $\wround_{ij}\coloneqq m_{ij}/K$, and so $|\wround_{ij}-\wnew_{ij}|\leq 1/2K$ for every pair of distinct vertices $i,j\in[2n]$.
Note that the degree of vertex $i$ in $\Ground$ is $\dround(i) \coloneqq \sum_{j \neq i} \wround_{ij}$. This gives us Laplacian $L_{R}$ with entries
\[(L_{R})_{ij} = \begin{cases}
    \dround(i) &\text{ if } i = j \\ -\wround_{ij} &\text{ if } i \neq j \, .
\end{cases} \]
Also note that diagonal matrix $\Dround$ with entries $(\Dround)_{ii} = \dround(i)$ is the degree matrix of $\Ground$. The normalized Laplacian of this graph is thus $\Lround = \Dround^{-1/2}L_{R}\Dround^{-1/2}$. 

\begin{proof}[of \cref{lem:op-norm}]
Since there are $2n - 1$ possible edges incident to a vertex $i$, and each edge weight changes by at most $1/2K$, it follows that a given vertex's degree changes by at most $r \coloneqq (2n-1)/2K$, or $|\dround(i) - \dnew(i)| \leq r$. 
In each row of $L_R-\Lnew$, the absolute value of the diagonal entry is at most $r$, and the sum of the absolute values of the off-diagonal entries is at most $r$. Since $L_R-\Lnew$ is symmetric, it follows that $\|L_R-\Lnew\|_{\op}\leq 2r$.
Note that $K\geq 2n$, so $r<1/2$. Furthermore, recall from \cref{sec:wtunq} and \cref{sec:mult} that $2\leq\dnew(i),\dround(i)\leq 4$ for every $i\in[2n]$.

To account for the change in the normalization, we consider the diagonal matrix $S\coloneqq\Dround^{-1/2}\Dnew^{1/2}$, with diagonal entries $S_{ii}=\sqrt{\dnew(i)/\dround(i)}$. By the degree bounds above, we have
\[
    |S_{ii}-1| = \frac{|\sqrt{\dnew(i)}-\sqrt{\dround(i)}|}{\sqrt{\dround(i)}} = \frac{|\dnew(i)-\dround(i)|}{\sqrt{\dround(i)}(\sqrt{\dnew(i)}+\sqrt{\dround(i)})} \leq \frac{r}{4}.
\]
Recall that $S$ is diagonal. Thus, $\|S-I\|_{\op}=\max_i|S_{ii}-1|\leq r/4$, and consequently $\|S\|_{\op}\leq 1+r/4\leq 2$.

We also have the exact identities
\[\Lround = S\Lwtunq S + \Dround^{-1/2} ( L_{R} - L_{E})\Dround^{-1/2} \quad \text{and} \quad S\Lwtunq S - \Lwtunq = (S - I)\Lwtunq S + \Lwtunq(S-I)\]
Since $\|\Lwtunq\|_{\op}\leq 2$ and $\|\Dround^{-1/2}\|_{\op}^2=\max_i 1/\dround(i)\leq 1/2$, we have
\[
\begin{aligned}
    \|\Lround-\Lwtunq\|_{\op}
    &\leq 2\|S-I\|_{\op}(\|S\|_{\op}+1)+\frac12\|L_R-L_E\|_{\op}\\
    &\leq 2\cdot\frac{r}{4}\cdot 3+\frac12\cdot 2r
    =\frac{5r}{2}\leq\frac{5n}{2K}.
\end{aligned}
\]
Let $\Delta\coloneqq 5n/2K$. By Weyl's inequality (\cref{thm:weyl}), we have $|\lambda'_i-\lambda_i|\leq\Delta$ for every $i\in[2n]$, where $\lambda_i$ and $\lambda'_i$ are the $i$-th smallest eigenvalues of $\Lwtunq$ and $\Lround$, respectively. Recall from \cref{lem:simple-spectrum} that $g_\lambda\geq 1/(10^5n^3)$. Since $K=10^7n^5$, we have
\[
    \frac{\Delta}{g_\lambda}\leq\frac{5n\cdot 10^5n^3}{2\cdot 10^7n^5}=\frac{1}{40n}.
\]
Thus, for every $1\leq i<j\leq 2n$,
\[
    \lambda'_j-\lambda'_i\geq\lambda_j-\lambda_i-2\Delta\geq g_\lambda-2\Delta\geq\frac{g_\lambda}{2}.
\]
Hence, the eigenvalues remain distinct and maintain the same ordering.

Let $v'_k$ be any nontrivial unit eigenvector of $\Lround$ corresponding to eigenvalue $\lambda'_k$, where $2\leq k\leq 2n$. Let $v_k$ be a unit eigenvector of $\Lwtunq$ corresponding to $\lambda_k$. Since the eigenvalues are simple, these eigenvectors are unique up to sign. We choose the sign of $v_k$ such that $v_k^\top v'_k\geq 0$, ensuring that the distance between the two eigenvectors is minimized over the two possible signs.

Since $\|\Lround-\Lwtunq\|_{\op}\leq\Delta<g_\lambda/2$, by Davis--Kahan (\cref{thm:davis-kahan}), we have
\[\|v'_k - v_k\|_\infty \leq \|v'_k - v_k\|_2 \leq \frac{\sqrt2 \Delta}{g_\lambda - \Delta} \leq \frac{2\sqrt{2}\Delta}{g_\lambda} \]

Recall from \cref{lem:eigenvector-stability} that, since $v_k$ is nontrivial, for each of the two cycles $C$, there exist vertices $i,j\in C$ such that $v_k(i)\geq g_\nu$ and $v_k(j)\leq -g_\nu$. Furthermore, since $\Delta/g_\lambda\leq 1/(40n)$ and $n\geq 3600$, we have
\[
    \|v'_k-v_k\|_\infty\leq\frac{2\sqrt{2}\Delta}{g_\lambda}\leq\frac{\sqrt{2}}{20n}\leq\frac{1}{40\sqrt n}=\frac{g_\nu}{2}.
\]
Thus, for the same choice of $i,j$, we have $v'_k(i)\geq v_k(i)-g_\nu/2\geq g_\nu/2$ and $v'_k(j)\leq v_k(j)+g_\nu/2\leq-g_\nu/2$.
\end{proof}

\begin{proof}[of \cref{lem:makemult}]
Let $\Around, \Dround, L_{R}$ be the adjacency, degree, and Laplacian matrices of weighted graph ${\Ground}$. Similarly, let $\Amult, \Dmult, {L}_{M}$ be the adjacency, degree, and Laplacian matrices of multigraph ${\Gmult}$. We will compare adjacency and degree matrices of the two graphs. 
Recall that for distinct vertices $i,j$, the weight of $(i,j)$ in $\Ground$ is $\wround_{ij}=m_{ij}/K$, whereas its multiplicity in $\Gmult$ is $m_{ij}$. Since both adjacency matrices have zero diagonal, it follows that $\Amult=K\Around$. Furthermore, since the degree of each vertex is the sum of the entries in the corresponding row of the adjacency matrix, we have $\dmult(i)=K\dround(i)$ for every vertex $i$, and hence $\Dmult=K\Dround$.
Since every edge weight is multiplied by $K$, both the total weight crossing any cut and the degree sum on each side are multiplied by $K$. Hence, $\phi_{\Gmult}(S)=\phi_{\Ground}(S)$ for every cut $S$. Furthermore, by definition of the Laplacian, $L_M=\Dmult-\Amult=K(\Dround-\Around)=KL_R$. Since $(K\Dround)^{-1/2}=K^{-1/2}\Dround^{-1/2}$ and $K^{-1/2}KK^{-1/2}=1$, it follows that
\[
    \Lmult=\Dmult^{-1/2}L_M\Dmult^{-1/2}=(K\Dround)^{-1/2}(KL_R)(K\Dround)^{-1/2}=\Dround^{-1/2}L_R\Dround^{-1/2}=\Lround. \qedhere
\]
\end{proof}

\section{Proofs of Eigenspace of the Subdivided Graph}\label{sec:subdiv_pfs}
In this section we complete the proofs of lemmas introduced in \cref{sec:subdiv}.

Recall that $\Gmult=(V,E)$ is the connected multigraph constructed in \cref{sec:mult}, which contains an odd cycle. The subdivided graph is $\Gsubdiv = (V',E')$ where $V' = V_V \cup V_E$ and $E' = \{(i,e) : i \in V_V, e \in V_E, i \in e\}$. Here, $V_V$ is the set of original vertices of $\Gmult$, and $V_E$ is the set of new vertices, one for each individual edge of $\Gmult$.
We also have
\(
    \Pmult \coloneqq \Dmult^{-1/2}\Amult\Dmult^{-1/2},
    \) and let \(
    \Psubdiv \coloneqq \Dsubdiv ^{-1/2}\Asubdiv \Dsubdiv ^{-1/2}
\) where $A$ is the adjacency matrix of a graph, and $D$ is the degree matrix.
Recall that $2n=|V|$ and let $m=|E|$, counting
parallel edges separately, and 
for $i\in V_V$, let $E(i)$ denote the set of individual edges
of ${\Gmult}$ incident to $i$.

We derive the eigenvalues and eigenvectors of the normalized adjacency matrix $\Psubdiv$, extending the argument in \cite{SubdivLaplacian} to multigraphs. Recall that $\Lsubdiv=I-\Psubdiv$, so passing to the normalized Laplacian replaces each eigenvalue $\mu$ by $1-\mu$ and leaves the eigenvectors unchanged. Throughout the proofs, we use subscripts to describe indices of vectors (i.e. $v_i$ rather than $v(i)$) and we write $d_i=\dsubdiv(i)$ for $i\in V'$. In particular, $d_i=\dmult(i)$ for $i\in V_V$ and $d_e=2$ for $e\in V_E$.
\begin{proof}[of \cref{lem:subdiv-eigenval}]
Each parallel edge is treated as a distinct element of $E$ and gives a distinct vertex in $V_E$. All sums over edges count parallel edges separately. For each original vertex $i\in V_V$, its degree $d_i$ is unchanged by subdivision, so $d_i=\sum_{j\in V}(\Amult)_{ij}$.

Let $\mu$ be an eigenvalue of $\Psubdiv $ with eigenvector
    $v$. Thus,
    \[\mu v_i = (\Psubdiv  v)_i = \sum_{j = 1}^N(\Psubdiv )_{ij}v_j =  \sum_{j = 1}^N\frac{(\Asubdiv )_{ij}}{\sqrt{d_id_j}}v_j\]
    For a vertex $i \in V_V$, this sum over vertices $e$ has term 
$(\Asubdiv )_{ie} = 1$ when $e \in V_E$ and the edge corresponding to $e$ in ${\Gmult}$ is incident to the vertex corresponding to $i$, or $e \in E(i)$. Otherwise, $(\Asubdiv )_{ie} = 0$.
    Since every vertex in $V_E$ has degree $2$, the
    eigenvector equations are
    \begin{equation}\label{eq:subdiv-original}
        \mu v_i
        =\sum_{e \in V'}\frac{(\Asubdiv )_{ie}}{\sqrt{d_id_e}}v_e
        =\sum_{e\in E(i)}\frac{v_e}{\sqrt{2d_i}}
        \qquad \forall \, i\in V_V,
    \end{equation}
    On the other hand, for a vertex $e \in V_E$, the sum over vertices $i$ has term $(\Asubdiv )_{ei} = 1$ when $i \in V_V$ is one of the two endpoints of the edge corresponding to $e$ in ${\Gmult}$. We will call these two endpoints $j$ and $k$, i.e. $e \in V_E$ is the edge $(j,k)$ in ${\Gmult}$. Otherwise, $(\Asubdiv )_{ei} = 0$. Thus,
    \begin{equation}\label{eq:subdiv-new}
        \mu v_e
        = \sum_{i \in V_V}\frac{(\Asubdiv )_{ei}}{\sqrt{d_ed_i}}v_i
        =\frac{v_j}{\sqrt{2d_j}}
         +\frac{v_k}{\sqrt{2d_k}}
        \qquad \text{for every } e\in V_E \text{ with endpoints } j,k.
    \end{equation}
Assume now that $\mu\ne0$. Substituting the second equation into the first, and
    counting each parallel edge separately, gives
    \[
        2\mu^2v_i
        =\sum_{j\in V}(\Amult)_{ij}
        \left(
            \frac{v_i}{d_i}
            +\frac{v_j}{\sqrt{d_i d_j}}
        \right)
        =v_i+\sum_{j\in V}
        \frac{(\Amult)_{ij}v_j}{\sqrt{d_i d_j}}
    \]
    Let $u$ be the restriction of $v$ to $V_V$, so that $u_i=v_i$ for every $i\in V_V$. Subtracting $v_i$ from both sides of the preceding equation, we obtain
\[
    (2\mu^2-1)u_i = \sum_{j\in V}\frac{(\Amult)_{ij}u_j}{\sqrt{d_i d_j}} = (\Pmult u)_i.
\]
If $u = 0$, \eqref{eq:subdiv-new} would give $\mu v_e=0$ for every $e\in V_E$. Since $\mu\ne0$, every entry of $v$ would then be zero, contradicting that $v$ is an eigenvector. Therefore, $2\mu^2-1$ is an eigenvalue of $\Pmult $.

Conversely, let $\lambda$ be an eigenvalue of $\Pmult$ with eigenvector $u$. We first show that $\lambda>-1$. For each edge $e\in E$, let $i,j$ denote its endpoints. Expanding the following sum of squares and using $\Pmult u=\lambda u$ gives
\begin{align*}
    \sum_{e\in E}
    \left(\frac{u_i}{\sqrt{d_i}}+\frac{u_j}{\sqrt{d_j}}\right)^2 
    &\quad=
    \sum_{e\in E}
    \left(\frac{u_i^2}{d_i}+\frac{u_j^2}{d_j}\right)
    +2\sum_{e\in E}\frac{u_i u_j}{\sqrt{d_i d_j}} \\
    &\quad=
    \sum_{i\in V}d_i\frac{u_i^2}{d_i}
    +\sum_{i,j\in V}\frac{(\Amult)_{ij}u_i u_j}{\sqrt{d_i d_j}} \\
    &\quad=
    \sum_{i\in V}u_i^2
    +\sum_{i\in V}u_i
    \left(\sum_{j\in V}\frac{(\Amult)_{ij}u_j}{\sqrt{d_i d_j}}\right) \\
    &\quad=
    \sum_{i\in V}u_i^2+\sum_{i\in V}u_i(\lambda u_i) \quad=
    (1+\lambda)\sum_{i\in V}u_i^2.
\end{align*}
Since $u\ne0$, this implies $\lambda\ge-1$. If $\lambda=-1$, every square must be zero, so
\[
    \frac{u_i}{\sqrt{d_i}}=-\frac{u_j}{\sqrt{d_j}}
    \qquad\text{for every edge }(i,j)\in E.
\]
Following these equalities around an odd cycle forces the entries on that cycle to be zero. Connectedness then forces every entry of $u$ to be zero, a contradiction. Hence $\lambda>-1$.
This implies that for
\[
    \mu=\pm\sqrt{\frac{1+\lambda}{2}},
\]
we have $\mu\ne0$. Define a vector $v$ on $V'$ by keeping the original entries $v_i=u_i$ for $i\in V_V$, and setting the remaining entries 
\[
    v_e=\frac{1}{\mu}
    \left(\frac{u_i}{\sqrt{2d_i}}+\frac{u_j}{\sqrt{2d_j}}\right)
    \qquad \text{for every } e\in V_E \text{ with endpoints } i,j.
\]
The eigenvector equation \eqref{eq:subdiv-new} holds by construction. Also, for an original vertex $i$,
\[
    \sum_{e\in E(i)}\frac{v_e}{\sqrt{2d_i}}
    =\frac{1}{2\mu}\left(u_i+\sum_{j\in V}\frac{(\Amult)_{ij}u_j}{\sqrt{d_i d_j}}\right)
    =\frac{1+\lambda}{2\mu}u_i
    =\mu v_i.
\]
Thus \eqref{eq:subdiv-original} holds as well, proving that $\Psubdiv v=\mu v$. Moreover, $v\ne0$ because it contains original entries from the nonzero vector $u$.

To compare multiplicities, fix $\lambda$ and one of its two corresponding values of $\mu$. We have shown that every eigenvector of $\Pmult $ with eigenvalue $\lambda$ extends to an eigenvector of $\Psubdiv $ with eigenvalue $\mu$, and that every eigenvector for $\mu$ is obtained this way. The added entries are uniquely determined by the original entries through \eqref{eq:subdiv-new}. Since this equation is linear, a linear combination of these extended vectors is zero if and only if the same linear combination of their original entries is zero. Consequently, extending the vectors preserves linear independence in both directions. Since both matrices are symmetric, $\lambda$ and $\mu$ have the same multiplicity.

Distinct eigenvalues of $\Pmult $ give distinct positive roots and distinct negative roots, and as proven above, none of these roots have value zero. The $2n$ eigenvalues of $\Pmult $, counted with multiplicity, therefore produce exactly $4n$ nonzero eigenvalues of $\Psubdiv $. Our first calculation shows that every nonzero eigenvalue of $\Psubdiv $ is accounted for in this way. Since $\Psubdiv $ has $2n+m$ eigenvalues in total, the remaining $m-2n$ eigenvalues are zero.
\end{proof}

We now establish the remaining properties of the eigenvectors of $\Psubdiv$.
\begin{proof}[of \cref{lem:subdiv-eigenvec}]
    The construction and its converse were established
    in the preceding proof.

    Now suppose $\Psubdiv v=0$. By equation \eqref{eq:subdiv-new} in the proof of \cref{lem:subdiv-eigenval},
    every edge $(i,j)$ of $\Gmult$ satisfies
    \[
        \frac{v_i}{\sqrt{d_i}}
        =-\frac{v_j}{\sqrt{d_j}}.
    \]
    Following these equalities around an odd cycle forces
    the coordinates on that cycle to vanish. Connectedness
    then forces $v_i=0$ for every $i\in V_V$.
\end{proof}
\end{document}